\documentclass[10pt,letterpaper,twocolumn]{article}

\usepackage[T1]{fontenc}

\usepackage{geometry}
\usepackage{setspace}

\usepackage[
    backend=biber,
    style=chem-acs,
    sorting=none,
    articletitle=true,
    doi=true
]{biblatex}

\usepackage{graphicx}
\graphicspath{{Figures/}}
\usepackage{float}
\newfloat{scheme}{htbp}{los}
\floatname{scheme}{Scheme}
\floatname{chart}{Chart}
\newfloat{graph}{htbp}{loh}
\newcommand{\mos}{\ensuremath{\mathrm{MoS_2}}}
\newcommand{\vmos}{\ensuremath{\mathrm{Mo}_{1-x}\mathrm{V}_{x}\mathrm{S}_{y}}}
\newcommand{\eg}{\ensuremath{E^{1}_{2g}}}
\newcommand{\ag}{\ensuremath{A_{1g}}}
\newcommand{\wn}{\ensuremath{\mathrm{cm}^{-1}}}

\usepackage{chemformula} % Formulas using \ch{}
\usepackage[version = 4]{mhchem} % Formulas using \ce{}

\usepackage{authblk}

\author[1]{Diego Delfino*}
\author[2]{Ankit Kumar Yadav}
\author[1]{Jonathan S. Austin}
\author[3]{Pardis Adams}
\author[1]{Natalie Wende}
\author[1,4,5]{Michel Calame}
\author[1]{Ivan Shorubalko}
\author[6]{Chun Zhou}
\author[6]{Hannu-Pekka Komsa }
\author[1]{Martina Cihova}
\author[7]{Mohammad Bagheri}
\author[2]{Ambesh Dixit}
\author[1,3]{Mirjana Dimitrievska*}

\affil[1]{Swiss Federal Laboratories for Materials Science and Technology (Empa), Dübendorf, Switzerland}
\affil[2]{Department of Physics, Indian Institute of Technology Jodhpur, Jodhpur, India}
\affil[3]{Department of Chemistry, University of Zurich, Zurich, Switzerland}
\affil[4]{Department of Physics, University of Basel, Basel, Switzerland}
\affil[5]{Swiss Nanoscience Institute, University of Basel, Basel, Switzerland}
\affil[6]{Advanced Electronics Center, University of Oulu, P.O. Box 4500, FI-90014 Oulu, Finland}
\affil[7]{Department of Physics, University of Jyväskylä, Jyväskylä, Finland}

\title{Vanadium Shapes Crystal Morphology, Disorder, and Excitons in Layered MoS$_2$}

\date{\small *Corresponding authors: 
\texttt{mirjana.dimitrievska@empa.ch, diego.delfino@empa.ch}}

\begin{document}
\raggedbottom

\twocolumn[
\begin{@twocolumnfalse}

\maketitle

\begin{abstract}
Chemical modification of two-dimensional semiconductors offers a promising route to tailor their physical properties, yet its influence on crystal growth and the accompanying structural and electronic disorder remains poorly understood. Here, we show that increasing V incorporation in MoS$_2$ is followed by a morphological evolution from triangular to tricorn and six-armed star-shaped flakes. Combining Raman spectroscopy with density functional theory calculations, we observe a redistribution of phonon states involving both the metal and sulfur sublattices, followed by enhanced disorder-related scattering and the emergence of in-plane anisotropy. These structural modifications lead to strong quenching of excitonic emission and increasing energetic disorder, in agreement with a broader distribution of localized electronic states. Spatially resolved Raman spectroscopy and Kelvin probe force microscopy show directional variations in lattice dynamics and surface potential that correlate with topographic inhomogeneities observed by atomic force microscopy, suggesting preferential V incorporation along specific growth directions. This has a direct impact on electrical transport properties with a reduction in conductance despite an increasingly pronounced acceptor-like gate response, showcasing the interplay between chemical doping and disorder. This highlights the importance of controlling not only the concentration but also the spatial distribution of incorporated elements when engineering the optoelectronic properties of two-dimensional semiconductors.
\end{abstract}

\begin{center}
    {\includegraphics[width=9cm,height=4cm,keepaspectratio]{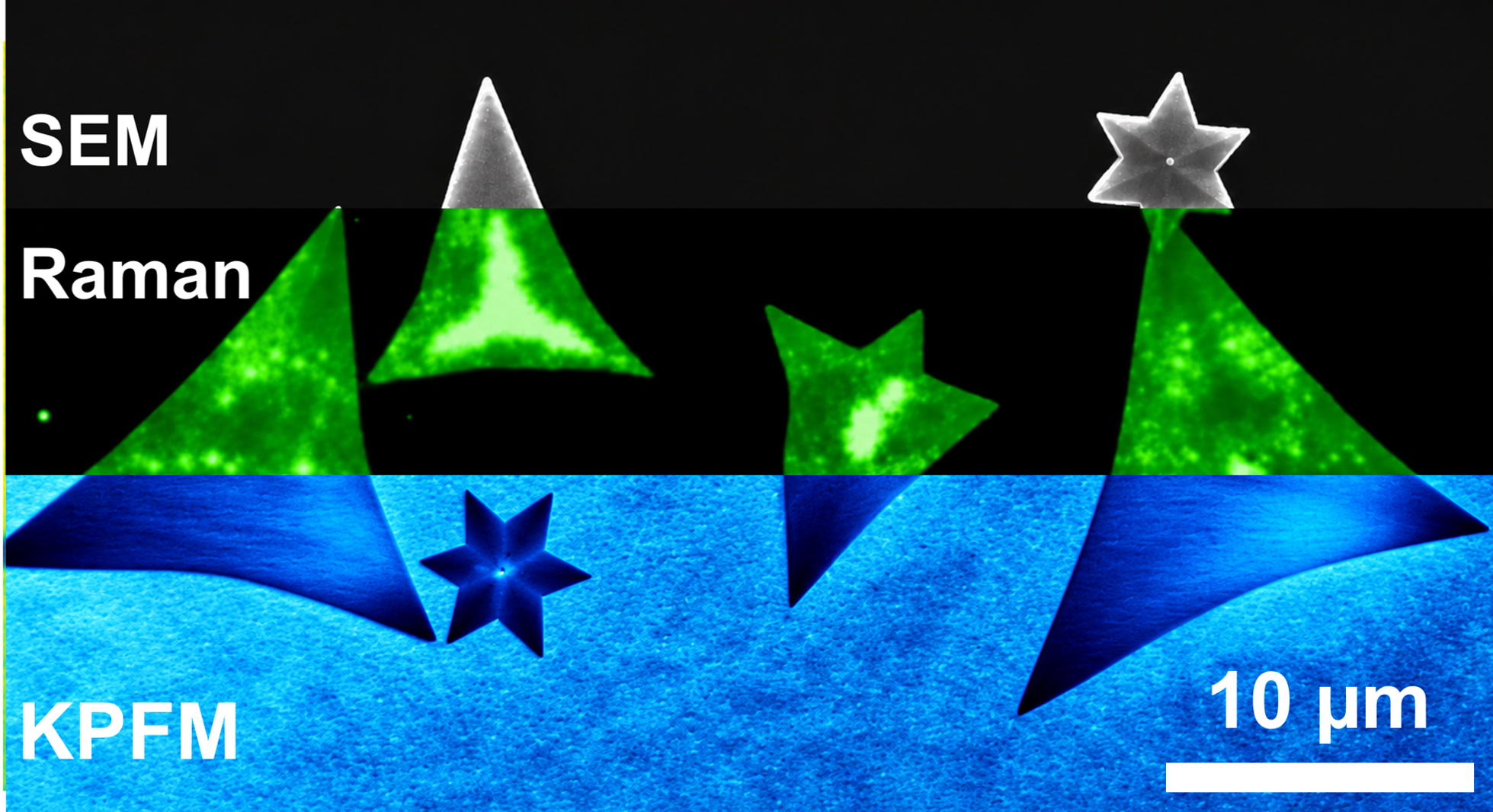}}
\end{center}

\medskip

\noindent
\textbf{Keywords:}
vanadium, molybdenum disulfide, crystal morphology,
structural and electronic disorder, exciton localization

\bigskip

\end{@twocolumnfalse}
]


\section{Introduction}

The physical properties of two-dimensional transition metal dichalcogenides (TMDs) are strongly dependent on both their chemical composition and atomic arrangement. In molybdenum disulfide (MoS$_2$), the reduction in thickness from bulk to a monolayer changes the nature of the fundamental optical transition, resulting in a pronounced photoluminescence (PL) associated with direct transitions at the $K$ and $K'$ valleys of the Brillouin zone.\cite{Splendiani2010,Tonndorf2013} In addition to controlling the number of layers, chemical modification of the transition-metal sublattice provides a way of altering the electronic structure, carrier transport and lattice dynamics. Unlike modifications introduced after synthesis, incorporation of a foreign transition metal during growth may simultaneously influence the processes that determine the crystal morphology and the physical properties of the resulting material.

Vanadium (V) is particularly interesting in this context, as the replacement of Mo by V changes the local coordination environment and the electronic occupancy of the transition-metal sites. Incorporation of V into MoS$_2$ has been associated with changes in charge transport, excitonic emission, and defect-related electronic states.\cite{Zou2021,Li2021Doping,Zheng2023,Mangalassery2026} Zou \textit{et al.}\ demonstrated chemical vapor deposition (CVD) of V-containing monolayers over a reported concentration range of 0.3--13.1 at.\%, with the emergence of V-associated Raman peaks.\cite{Zou2021} V-substituted films with higher nominal metal-site fractions (0.18 and 0.30) and sulfur vacancies have also been reported, exhibiting lattice distortion and suppressed PL.\cite{Huang2026} At high V contents, a description based on isolated dopant atoms in an otherwise unperturbed MoS$_2$ lattice may no longer be sufficient, as changes in local bonding, lattice disorder, and the distribution of electronic states can become increasingly important.

The incorporation of V during material formation can furthermore modify crystal morphology. The lateral shape of CVD-grown MoS$_2$ is determined by the formation energies and propagation velocities of inequivalent edges, which depend on the local chemical potentials, precursor supply, and attachment of growth species.\cite{Dong2023} Thus, chemical modifications of the growth environment can influence both the composition of the resulting crystals and their geometry. Miao \textit{et al.}\ demonstrated that increasing the relative V precursor supply can promote branched growth, with contributions from local Mo availability, etching, and edge energetics.\cite{Miao2024}

Here, we investigate the influence of V incorporation on the morphology, lattice dynamics and optoelectronic properties of MoS$_2$ flakes grown by atmospheric-pressure CVD. The coexistence of triangular, tricorn and star-shaped flakes on a single substrate provides a platform for investigating these properties across a broad range of V concentrations. Combining Raman spectroscopy with DFT calculations, we examine how V incorporation modifies the local bonding environment, introduces structural disorder and alters the lattice dynamics of the entire alloy. Polarization-dependent Raman spectroscopy is further used to investigate the evolution of lattice symmetry and the emergence of an anisotropic vibrational response. Low-temperature PL spectroscopy provides insight into the influence of V incorporation on excitonic emission, energetic disorder and exciton localization. Finally, by combining spatially resolved Raman spectroscopy with atomic force microscopy (AFM) and Kelvin probe force microscopy (KPFM), we investigate the spatial distribution of structural and electronic properties within individual flakes, while electrical transport measurements provide insight into the corelation between V-induced disorder and charge carrier transport. Our results establish a close relationship between V incorporation, crystal morphology, lattice symmetry and optoelectronic properties, highlighting the importance of controlling both the concentration and spatial distribution of V during crystal growth.

\section{Results}

\subsection{Vanadium Incorporation and Crystal Morphology}

\begin{figure*}[!t]
    \centering
    \includegraphics[width=\textwidth]{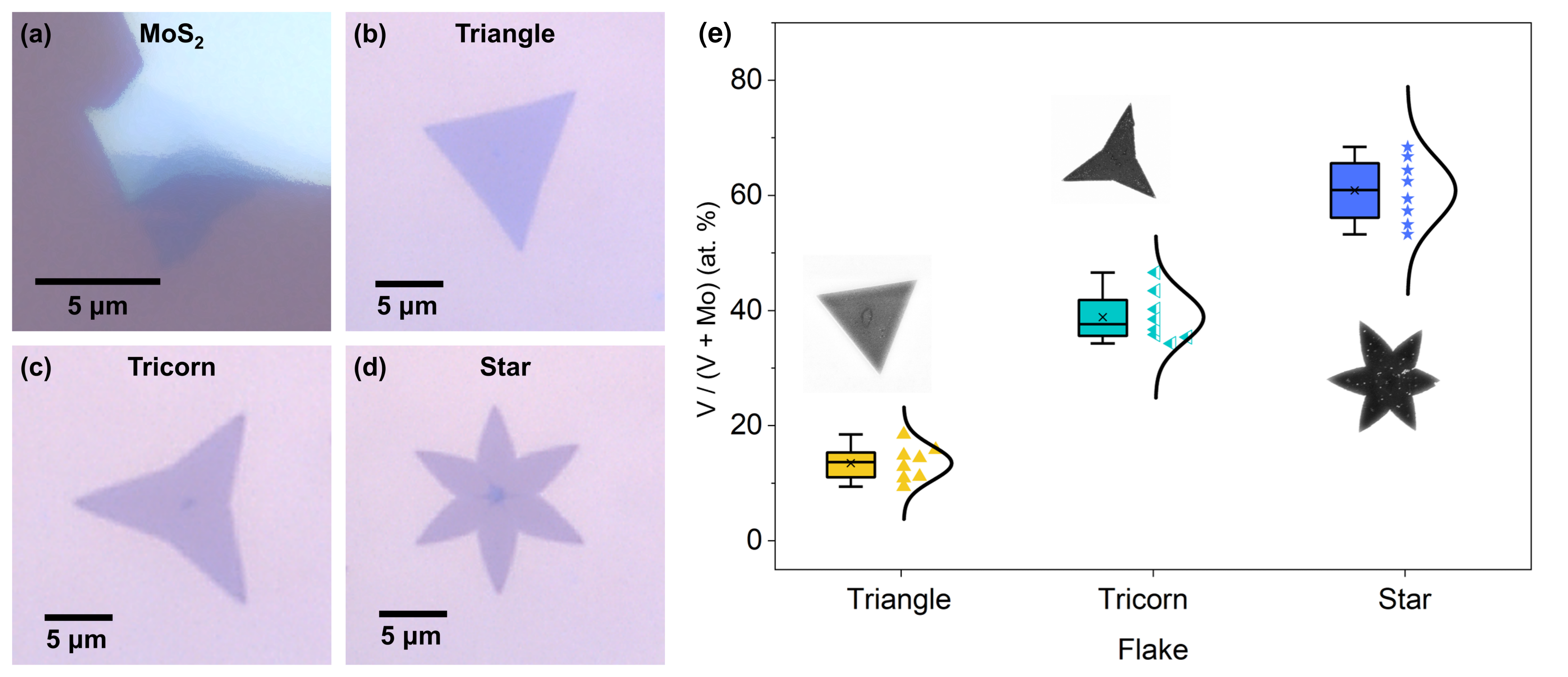}    \caption{Optical microscopy images of (a) exfoliated MoS$_2$ and V-containing flakes with (b) triangular, (c) tricorn, and (d) star-shaped morphologies. (e) Distribution of the EDS-derived relative V content for triangular, tricorn, and star-shaped flakes, with representative SEM images of each morphology.}
    \label{fig:optical}
\end{figure*}

We start by investigating the three characteristic morphologies of V-containing \mos{} flakes grown on the same SiO$_2$/Si substrate by optical microscopy (Figure~\ref{fig:optical}a-d). The triangular flakes show three approximately straight edges, whereas the tricorn flakes retain three principal tips separated by concave edges. The star-shaped flakes have six arms extending from a common central region. The lateral dimensions of the flakes are approximately 5--25~$\mu$m. AFM measurements of a representative tricorn flake show thicknesses of approximately 2.7--3.5~nm (Figure~S1 in the Supporting Information). Comparable thicknesses are observed across all three flake morphologies, consistent with few-layer rather than monolayer structures. An exfoliated bilayer \mos{} flake is included as a reference for the vibrational and PL measurements. The coexistence of different morphologies under nominally identical growth conditions suggests that the formation of individual flakes is sensitive to local variations in the growth environment and chemical composition.

To establish whether the observed morphological differences are accompanied by compositional variations, Energy-dispersive X-ray spectroscopy (EDS) measurements in a scanning electron microscope, were performed on eight flakes of each morphology, with five measurement positions averaged for each flake. The relative V content was calculated as the atomic fraction of V with respect to the total metal content, V/(Mo+V). As shown in Figure~\ref{fig:optical}e, the V content increases systematically from triangular ($14\pm3$~at.\%) to tricorn ($39\pm4$~at.\%) and star-shaped flakes ($61\pm5$~at.\%), where the uncertainties represent the standard deviation among the eight flakes in each group. The compositional distributions suggest a systematic variation in V content among the three flake morphologies. 

The presence of V on the CVD-grown flakes is independently confirmed by ToF-SIMS (Figure~S2 in the Supporting Information). The signals associated with $^{32}$S$^-$ and $^{98}$Mo$^+$ reproduce the lateral extent of both the reference and V-containing flakes, whereas the $^{51}$V$^+$ signal is only associated with the V-containing flakes and is not observed in the exfoliated sample. A distinct V mass peak is observed at $m/z\simeq50.939$ in the spectra of the V-containing sample. The ToF-SIMS data establish the association of V with the flakes but cannot distinguish substitutional V from V present in other local chemical environments. Moreover, matrix-dependent secondary-ion yields preclude a quantitative compositional comparison based on these signals alone.\cite{Seah2018}

It is important to distinguish the relative V enrichment established here from the absolute fraction of Mo sites occupied by V. In the EDS analysis, the overlap of the Mo L$\alpha$ and S K$\alpha$ emission lines, and uncertainties resulting from the small flake thickness relative to the electron interaction volume, limits the reliable determination of the absolute Mo:S ratio. This is why the reported V values are used to compare the three morphological populations and are not interpreted directly as stoichiometric mass fractions or as $x$ in \vmos. Throughout the following discussion, the notation \vmos{} is used to describe V-containing Mo--S flakes without assigning a specific sulfur stoichiometry or metal-site occupancy to each morphology.

\subsection{Structural Properties and Lattice Dynamics}

To investigate how V incorporation modifies the local bonding environment 
in \mos{}, we combine Raman spectroscopy with density functional theory 
(DFT) calculations to gain insight into the associated changes in lattice 
dynamics, structural disorder, and lattice symmetry.

\begin{figure*}[!t]
    \centering
    \includegraphics[width=\textwidth,height=0.70\textheight,keepaspectratio]{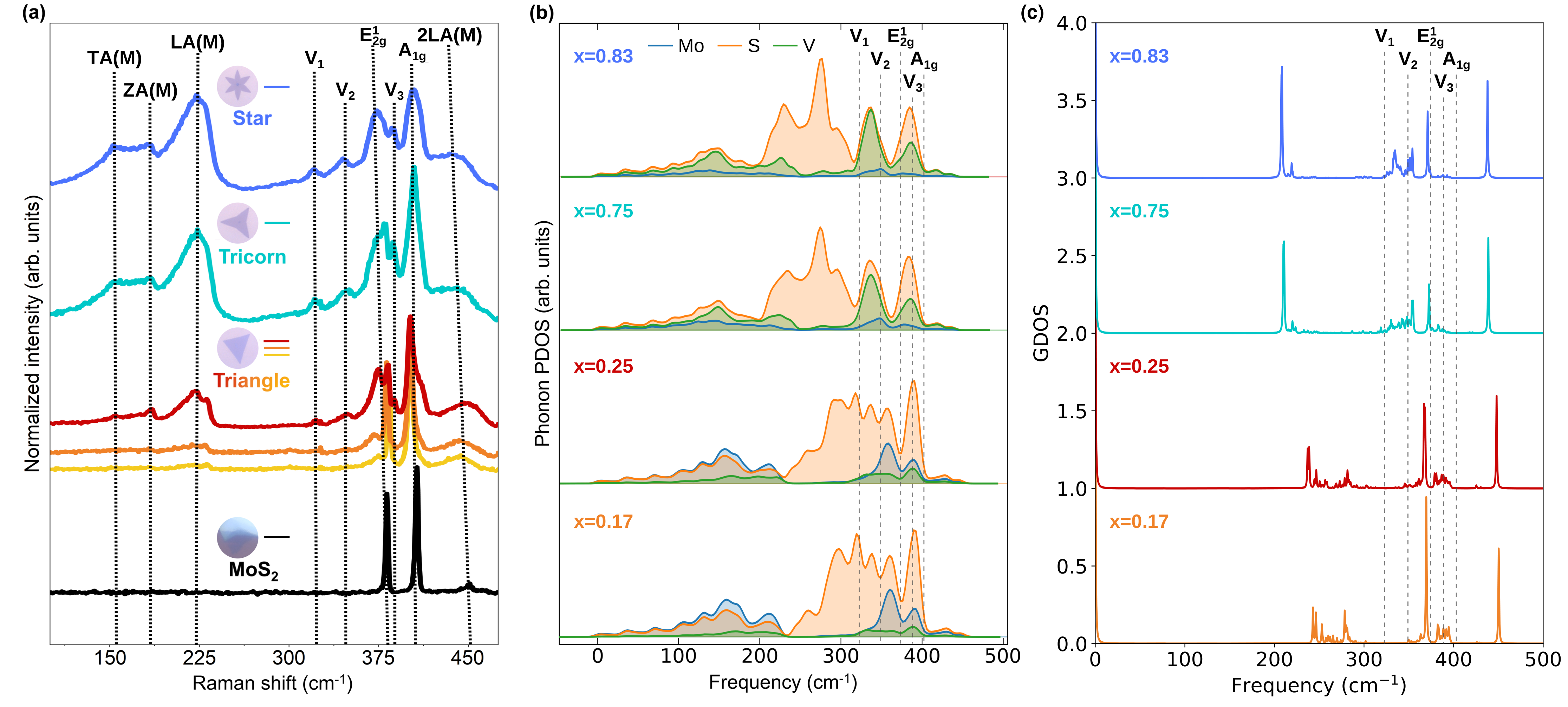}
    \caption{(a) Raman spectra of exfoliated \mos{} and representative triangular (three flakes), tricorn and star-shaped V-containing flakes measured at 4~K under 532~nm excitation, normalized to the integrated substrate Si Raman signal and vertically offset. (b) Calculated element-projected phonon densities of states (PDOS) and (c) $\Gamma$-point-weighted phonon densities of states (GDOS) for monolayer $\mathrm{Mo}_{1-x}\mathrm{V}_x\mathrm{S}_2$ with $x=0.17$, 0.25, 0.75 and 0.83. Dashed lines in (b,c) indicate the approximate experimental $V_1$, $V_2$ and $V_3$ frequencies (323, 349 and 389~\wn{}), respectively.}
    \label{fig:raman_spectra}
\end{figure*}

Figure~\ref{fig:raman_spectra}a compares the Raman spectra of the exfoliated \mos{} reference and representative triangular, tricorn and star-shaped flakes, measured at 4~K under 532~nm excitation. The reference spectrum is dominated by the two characteristic \mos{} vibrational modes associated with in-plane Mo and S motion and out-of-plane S motion, denoted by the conventional bulk-mode labels \eg{} and \ag, respectively.\cite{Placidi2015} Both features remain identifiable in the Raman spectra of V-containing flakes, indicating that vibrational motifs characteristic of \mos{} are preserved. However, the spectra undergo considerable modifications along the triangle--tricorn--star sequence, involving both the emergence of additional peaks and changes in the frequencies and shapes of the principal \mos{} modes.

The most pronounced changes at low frequencies are observed at approximately 152, 183 and 220--230~\wn, assigned to contributions from the transverse acoustic (TA), flexural acoustic (ZA) and longitudinal acoustic (LA) branches near the $M$ point of the \mos{} Brillouin zone, respectively.\cite{Placidi2015} In a perfect crystal, first-order Raman scattering predominantly probes phonons close to the Brillouin-zone center owing to conservation of crystal momentum. Local perturbations of translational symmetry, including substitutional disorder and vacancies, can relax this selection rule and allow finite-wave-vector phonons to contribute to the Raman spectrum. The LA($M$) band near 225~\wn{} has previously been established as a disorder-sensitive Raman feature in monolayer \mos.\cite{Mignuzzi2015} Its increasing intensity in the tricorn and star-shaped flakes, together with the additional low-frequency modes indicates a growing contribution from phonon scattering associated with lattice perturbations.

In addition to the acoustic phonon contributions, several peaks appear in the 320--400~\wn{} region. The peak labeled $V_1$, at 323~\wn{}, agrees with a V-associated Raman peak reported by Zou \textit{et al.}, whose intensity increased with both V substitution and adsorption of V species on the flake surface.\cite{Zou2021} Two additional peaks, $V_2$ and $V_3$, at 349 and 389~\wn{}, become more clearly resolved in the tricorn and star-shaped flakes, in agreement with earlier observations of V-containing \mos{}.\cite{Zheng2023} A broad shoulder on the low-frequency side of \eg{} also becomes increasingly pronounced. Contributions from V-rich sulfide regions should be considered, particularly at the high relative V contents measured in the star-shaped flakes. Raman modes of VS$_2$ have been reported near 322 and 379~\wn{} for different VS$_2$ samples,\cite{wang2021out,Li2019VS2} overlapping the frequency range of the V-associated modes and the principal in-plane mode. We therefore use $V_1$--$V_3$ to identify spectral contributions associated with V incorporation, which may include local alloy vibrations, V-rich sulfide regions, or modified phonons of the \mos{} host. The possible contribution of crystalline VS$_2$ is further investigated in the following sections by comparing the experimental Raman spectra with the calculated phonon densities of states of Mo--V--S alloys and investiagating the polarization dependence of the Raman modes in relation to the selection rules expected for VS$_2$ and the calculated alloy structures.

The \eg{} mode shifts from $381.7\pm0.5$~\wn{} in the triangular flake to $379.5\pm0.5$~\wn{} in the tricorn and $374.3\pm0.5$~\wn{} in the star, corresponding to a total softening of around 8~\wn. In contrast, the frequency of the  out-of-plane \ag{} mode does not change significantly. The pronounced redshift of the \eg{} mode (8~\wn) exceeds the typical frequency variations associated with changes in the number of layers in pristine \mos{}.\cite{Lee2010} Additionally, considering the lower atomic mass of V compared to Mo, a mass-related effect alone would be expected to shift the Raman mode frequencies towards higher values. Our DFT calculations show that V--S bonds (2.389 ~\AA) are shorter than Mo--S bonds (2.413 ~\AA), suggesting that V incorporation can introduce local lattice distortions and strain, in agreement with reported bonds in Ref. \cite{Lu2024}. The pronounced softening of the \eg{} mode can  be attributed, at least in part, to changes in the local bonding environment and strain induced by V incorporation.\cite{Conley2013,Doratotaj2016}

To investigate how V incorporation modifies the lattice dynamics of \mos{}, we performed DFT calculations of monolayer $\mathrm{Mo}_{1-x}\mathrm{V}_x\mathrm{S}_2$ alloys with different V concentrations on the metal sublattice. The calculated mixing energies are positive, with the largest values at intermediate compositions (Figure~S5). The configurational entropy favors mixing at elevated temperatures, particularly near the Mo-rich and V-rich limits, while intermediate compositions remain energetically unfavorable relative to the end members at temperatures relevant to growth. These results indicate a thermodynamic driving force for compositional segregation, although kinetically stabilized alloy regions may form during CVD. Four representative compositions ($x=0.17$, 0.25, 0.75 and 0.83) were selected for phonon calculations. Their calculated phonon dispersions contain no imaginary frequencies, confirming the dynamical stability of the selected configurations (Figure~S6). The model metal-site fractions are not directly equated with the EDX-derived relative V contents of the investigated flakes.

The element-projected phonon densities of states (PDOS) presented in Figure~\ref{fig:raman_spectra}b allow us to distinguish the atomic contributions to the lattice dynamics and evaluate their redistribution with V incorporation. At $x=0.17$ and 0.25, Mo contributes predominantly to the low-frequency acoustic phonons and to optical phonons in the 350--400~\wn{} range, whereas S contributes over a broad frequency range. At $x=0.75$ and 0.83, more pronounced V contributions appear near 340 and 380~\wn{}, accompanied by changes in the Mo and S contributions. The calculated PDOS demonstrates that V incorporation not only introduces V-related vibrations but also modifies the lattice dynamics of both the metal and sulfur sublattices.

To make a closer comparison with the experimental Raman spectra, Figure~\ref{fig:raman_spectra}c presents the $\Gamma$-point-weighted phonon density of states (GDOS) for the four investigated compositions. In the Mo-rich configurations ($x=0.17$ and 0.25), the GDOS exhibits a pronounced contribution around 370~\wn{} and weaker contributions at higher frequencies, including the region of the experimental $V_3$ peak. At $x=0.75$ and 0.83, additional phonon states become prominent in the 330--355~\wn{} region, close to the experimentally observed $V_1$ and $V_2$ peaks. The dashed lines in Figure~\ref{fig:raman_spectra}b,c indicate the positions of the experimentally observed Raman peaks, facilitating comparison with both the element-projected PDOS and GDOS. Given the large number of closely spaced phonon modes (321 nonzero-frequency modes per supercell, Table~S2) and the multitude of possible atomic configurations at each V concentration, a direct comparison of individual calculated Raman modes with the experimentally observed peaks would have limited physical significance. Instead, the appearance of phonon states in the frequency regions of the $V_1$--$V_3$ peaks in the calculated alloy structures supports their association with local Mo--V--S bonding environments rather than exclusively with separate VS$_2$ domains. This interpretation is further investigated through polarization-dependent Raman spectroscopy in the following section.

\subsection{Structural Symmetry and In-Plane Anisotropy}

To investigate the influence of V incorporation on the structural symmetry of the flakes and gain further insight into the origin of the V-induced Raman modes, polarization-dependent Raman measurements were performed in parallel and crossed polarization configurations. For the hexagonal $2H$-\mos{} structure, belonging to the $D_{6h}$ point group, group-theoretical analysis predicts that the Raman-active zone-center vibrations are
\begin{equation}
\Gamma_{\mathrm{Raman}}=A_{1g}+E_{1g}+2E_{2g}.
\end{equation}
The corresponding Raman tensors are given by\cite{Liu2021Polarization,Doratotaj2016}
\begin{equation}
\mathcal{R}(A_{1g})=
\begin{pmatrix}
a&0&0\\
0&a&0\\
0&0&b
\end{pmatrix},
\end{equation}
\begin{equation}
\mathcal{R}(E_{1g}^{(1)})=
\begin{pmatrix}
0&0&c\\
0&0&0\\
c&0&0
\end{pmatrix},
\quad
\mathcal{R}(E_{1g}^{(2)})=
\begin{pmatrix}
0&0&0\\
0&0&c\\
0&c&0
\end{pmatrix},
\end{equation}
\begin{equation}
\mathcal{R}(E_{2g}^{(1)})=
\begin{pmatrix}
d&0&0\\
0&-d&0\\
0&0&0
\end{pmatrix},
\quad
\mathcal{R}(E_{2g}^{(2)})=
\begin{pmatrix}
0&d&0\\
d&0&0\\
0&0&0
\end{pmatrix},
\end{equation}
where $a$, $b$, $c$ and $d$ are the Raman tensor elements, and the superscripts (1) and (2) distinguish the two degenerate components of the $E$ modes. The corresponding $A_1'$ and $E'$ modes of monolayer \mos{} ($D_{3h}$ point group) have the same in-plane Raman tensor components. In contrast, the alloy structures $\mathrm{Mo}_{1-x}\mathrm{V}_x\mathrm{S}_2$ obtained from DFT calculations belong to the $C_s$ point group, retaining the mirror plane parallel to the basal plane while losing the threefold rotational symmetry of pristine monolayer \mos. The phonon modes transform according to the $A'$ and $A''$ irreducible representations, with the calculated phonon frequencies and their symmetry assignments listed in Table~S2 of the Supporting Information. The corresponding Raman tensors are
\begin{equation}
\mathcal{R}(A')=
\begin{pmatrix}
a&d&0\\
d&b&0\\
0&0&c
\end{pmatrix},
\quad
\mathcal{R}(A'')=
\begin{pmatrix}
0&0&e\\
0&0&f\\
e&f&0
\end{pmatrix}.
\end{equation}
The reduction of symmetry from $D_{3h}$ to $C_s$ removes the symmetry-protected degeneracy of the $E'$ mode, with both components transforming according to the $A'$ representation. The $A_1'$ mode also transforms according to the $A'$ representation. This means that phonons belonging to different symmetry representations in pristine \mos{} can acquire the same symmetry upon V incorporation, allowing mixing between their vibrational eigenvectors.

The Raman scattering intensity of a given phonon mode is proportional to
\begin{equation}
I_s\propto K(\omega_p)
\left|\hat{e}_s^{T}\mathcal{R}\hat{e}_i\right|^2,
\label{eq:raman_tensor_intensity}
\end{equation}
where $\hat{e}_i$ and $\hat{e}_s$ are the polarization unit vectors of the incident and scattered light, respectively, and $\mathcal{R}$ is the Raman tensor of the corresponding phonon mode. The prefactor $K(\omega_p)$ accounts for the frequency and temperature dependence of the Raman scattering process:
\begin{equation}
K(\omega_p)=
\frac{\omega_i(\omega_i-\omega_p)^3}
{\omega_p\left[1-\exp(-\hbar\omega_p/k_BT)\right]},
\end{equation}
where $\omega_i$ and $\omega_p$ are the excitation and phonon frequencies, respectively, and $T$ is the temperature.\cite{nielsen2025,Flor2022} The polarization-dependent Raman measurements were performed in backscattering geometry from the (001) basal plane of the flakes. The incident and scattered polarization vectors are defined within the $xy$ plane as
\begin{equation}
\hat{e}_i=
\begin{pmatrix}
\cos\theta\\
\sin\theta\\
0
\end{pmatrix},
\quad
\hat{e}_s^{\parallel}=
\begin{pmatrix}
\cos\theta\\
\sin\theta\\
0
\end{pmatrix},
\quad
\hat{e}_s^{\perp}=
\begin{pmatrix}
-\sin\theta\\
\cos\theta\\
0
\end{pmatrix},
\end{equation}
where $\theta$ labels the polarization angle with respect to a fixed in-plane direction, and the superscripts $\parallel$ and $\perp$ correspond to parallel and crossed polarization configurations, respectively. The angular dependence of the Raman intensities for the different phonon symmetries is summarized in Table~\ref{tab:raman_selection_rules}.

\begin{table}[htbp]
\centering
\caption{Angular dependence of the Raman intensities for hexagonal \mos{} in basal-plane backscattering geometry.}
\label{tab:raman_selection_rules}
\begin{tabular}{lcc}
\hline
Phonon symmetry & Parallel & Crossed \\
\hline
$A_{1g}$ & $|a|^2$ & $0$ \\
$E_{1g}$ & $0$ & $0$ \\
$E_{2g}^{(1)}$ & $|d|^2\cos^2(2\theta)$ & $|d|^2\sin^2(2\theta)$ \\
$E_{2g}^{(2)}$ & $|d|^2\sin^2(2\theta)$ & $|d|^2\cos^2(2\theta)$ \\
$E_{2g}$ (total) & $|d|^2$ & $|d|^2$ \\
\hline
\end{tabular}
\end{table}

For the hexagonal \mos{} structure, the fully symmetric \ag{} mode has a polarization-independent intensity in the parallel configuration and is symmetry-forbidden in crossed polarization. Although the two degenerate components of the \eg{} mode have complementary $\cos^2(2\theta)$ and $\sin^2(2\theta)$ angular dependencies, their total Raman intensity remains constant in both configurations. The $E_{1g}$ mode is forbidden due to the absence of polarization components along the crystallographic $c$-axis. For the $C_s$ symmetry, the $A'$ Raman tensor has inequivalent diagonal elements ($a\neq b$) and nonzero off-diagonal elements within the basal plane. The corresponding angular dependencies are given in Table~\ref{tab:raman_selection_rules_cs}.

\begin{table*}[htbp]
\centering
\caption{Angular dependence of the Raman intensities for $C_s$ symmetry with a horizontal mirror plane ($\sigma_h$).}
\label{tab:raman_selection_rules_cs}
\begin{tabular}{lcc}
\hline
Phonon symmetry & Parallel & Crossed \\
\hline
$A'$ & $\left|P+D\cos(2\theta)+d\sin(2\theta)\right|^2$ & $\left|-D\sin(2\theta)+d\cos(2\theta)\right|^2$ \\
$A''$ & $0$ & $0$ \\
\hline
\end{tabular}

\smallskip
\footnotesize{$P=(a+b)/2$ and $D=(a-b)/2$.}
\end{table*}

Unlike the hexagonal structure, the $A'$ modes can have an angular dependence in both polarization configurations. In parallel polarization, the interference between the isotropic and anisotropic components of the Raman tensor introduces a $180^\circ$ periodicity. In crossed polarization, the isotropic contribution disappears due to the orthogonality of the incident and scattered polarizations, resulting in a $90^\circ$ periodicity of the anisotropic response. The analytical derivation of these selection rules and the calculated angular intensity profiles for different relative contributions of the isotropic and anisotropic Raman tensor elements are provided in the Supporting Information (Figure~S8). The $A''$ modes remain symmetry-forbidden in ideal basal-plane backscattering geometry.

\begin{figure*}[!t]
    \centering
    \includegraphics[
        width=\textwidth,
        height=0.70\textheight,
        keepaspectratio
    ]{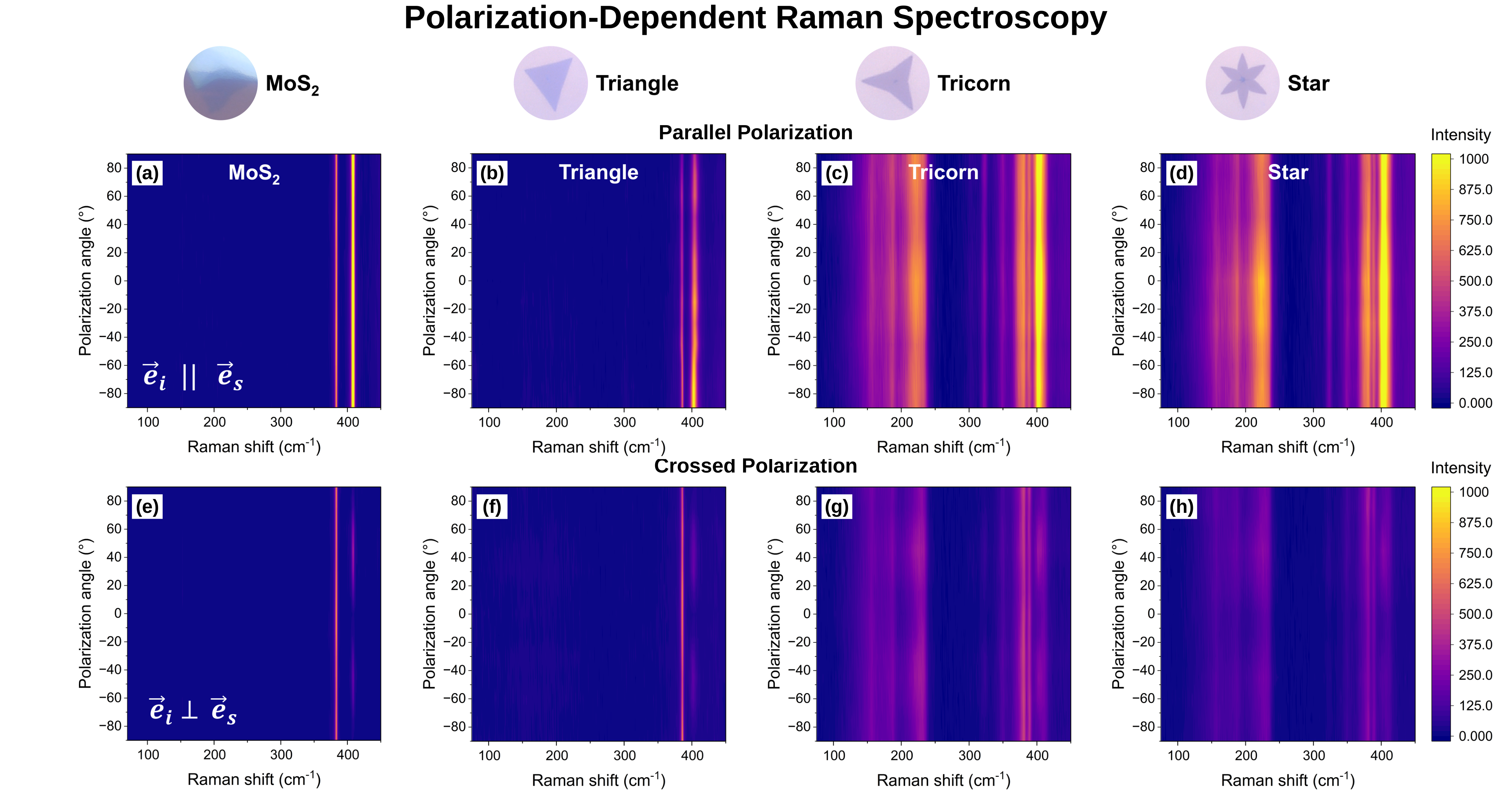}
    \caption{
        Polarization-resolved Raman spectra measured in backscattering geometry at room temperature under 532~nm excitation. (a--d) Raman intensity as a function of Raman shift and polarization angle in the parallel configuration. (e--h) Corresponding spectra in the perpendicular configuration.
    }
    \label{fig:raman_polarization}
\end{figure*}

\begin{figure*}[!t]
    \centering
    \includegraphics[
        width=\textwidth,
        height=0.70\textheight,
        keepaspectratio
    ]{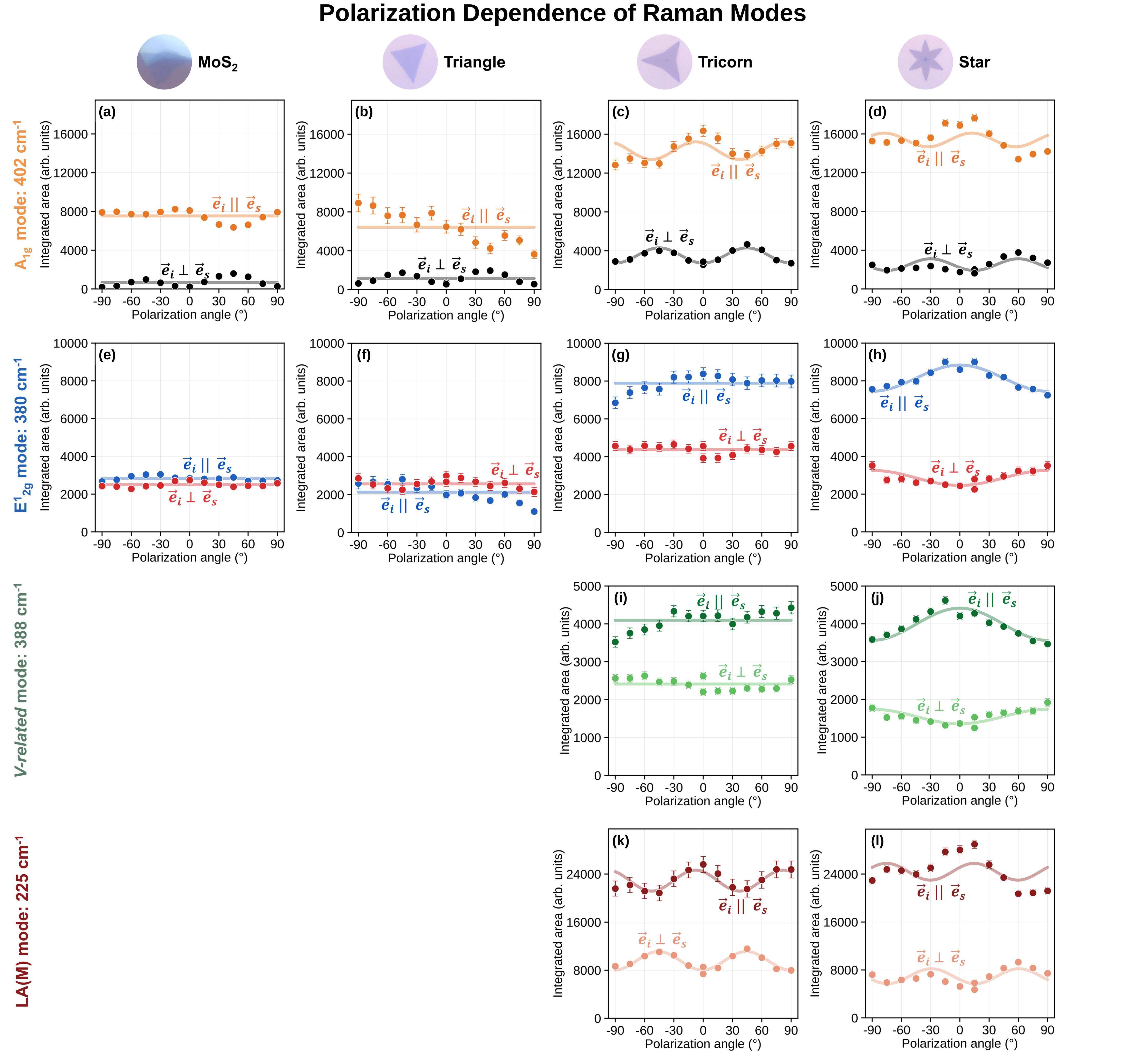}
    \caption{
        Polarization-angle dependence of the integrated Raman intensities for the reference and representative V-containing flakes.
        (a--d) A$_{1g}$ mode at 402~cm$^{-1}$.
        (e--h) E$_{2g}$ mode at 380~cm$^{-1}$.
        (i,j) V-related mode at 388~cm$^{-1}$ and (k,l) LA(M) mode at 225~cm$^{-1}$, both absent in triangular flakes and exfoliated MoS$_2$. Error bars represent the uncertainties obtained from the Raman peak fitting and, where not visible, are smaller than the data symbols.
    }
    \label{fig:raman_angular}
\end{figure*}

Figure~\ref{fig:raman_polarization} presents the polarization-dependent Raman spectra of the reference \mos{} and the triangular, tricorn and star-shaped flakes measured at room temperature under 532~nm excitation. The angular dependence of the integrated Raman intensities of the individual modes is presented in Figure~\ref{fig:raman_angular}.

The reference \mos{} flake follows the Raman selection rules given in Table~\ref{tab:raman_selection_rules}, with a nearly constant \eg{} intensity in both polarization configurations and a predominantly parallel-polarized \ag{} mode. A weak residual \ag{} intensity is observed in crossed polarization, with maxima at approximately $\pm45^\circ$, indicating incomplete polarization extinction in the experimental setup.\cite{Liu2024Retardance} The triangular flake shows a similar polarization dependence.

In the tricorn-shaped flake, the intensities of the \eg{} and $V_3$ bands remain nearly independent of the polarization angle, whereas the \ag{} and LA($M$) bands have a $90^\circ$ periodicity. The angular separation between the intensity maxima in the parallel and crossed configurations resembles the complementary $\cos^2(2\theta)$ and $\sin^2(2\theta)$ dependencies associated with anisotropic Raman tensor components. Such behavior is compatible with the $A'$ Raman tensor given in Table~\ref{tab:raman_selection_rules_cs}. The similar angular dependence of the \ag{} and LA($M$) peaks suggests that the corresponding scattering processes are sensitive to similar components of the effective Raman tensor.

A more pronounced modification of the Raman polarization dependence is observed in the star-shaped flake. Opposite to the tricorn, both the \eg{} and $V_3$ bands show a $180^\circ$ periodicity, with the parallel and crossed intensities varying approximately in antiphase. The $180^\circ$ periodicity in parallel polarization is consistent with the interference between the isotropic and anisotropic components of the $A'$ Raman tensor, as described in Table~\ref{tab:raman_selection_rules_cs}. Such a modification of the Raman tensor has previously been reported for \mos{} under anisotropic strain, where the reduction of structural symmetry lifts the degeneracy of the in-plane mode.\cite{Doratotaj2016} In the present case, the similar angular dependence of the \eg{} and $V_3$ modes argues against their assignment to the two components of a strain-induced splitting. Nevertheless, changes in the local metal--sulfur bonding environment upon V incorporation may induce anisotropic lattice distortions and local strain, contributing to the modification of the Raman tensors. The $180^\circ$ periodicity observed in crossed polarization, however, cannot be described by conventional symmetric Raman tensors of $C_s$ symmetry, suggesting additional contributions from anisotropic optical coupling or polarization mixing.

Unlike the \eg{} and $V_3$ bands, the \ag{} and LA($M$) bands of the star-shaped flake retain the $90^\circ$ periodicity observed in the tricorn. Interestingly, although the calculated alloy structures have $C_s$ symmetry for all investigated compositions, a pronounced in-plane Raman anisotropy is observed experimentally only in the star-shaped flake. At lower V contents, local symmetry variations may average out over the volume probed by Raman spectroscopy, preserving an effectively angle-independent response. A similar symmetry-averaging effect was previously observed in $\mathrm{CuInSnS_4}$, where the Raman response reflected the average crystal symmetry despite the presence of local symmetry breaking associated with cation disorder.\cite{Linke2026} The emergence of preferential in-plane scattering directions at higher V contents, together with the preferential softening of the \eg{} mode and the redistribution of the elemental contributions to the calculated PDOS, indicates that the in-plane lattice dynamics are particularly sensitive to V incorporation.

Together with the calculated PDOS and GDOS, the similar polarization dependence of the $V_3$ and \eg{} modes, which differs from the selection rules of undistorted VS$_2$, supports an interpretation of the V-associated Raman modes as vibrations arising from the modified local bonding environment within the Mo--V--S alloy rather than exclusively from separate crystalline VS$_2$ domains.

\subsection{The Effect of V Incorporation on Optoelectronic Properties of MoS$_{2}$}

\begin{figure*}[!t]
    \centering
    \includegraphics[
        width=\textwidth,
        height=0.72\textheight,
        keepaspectratio
    ]{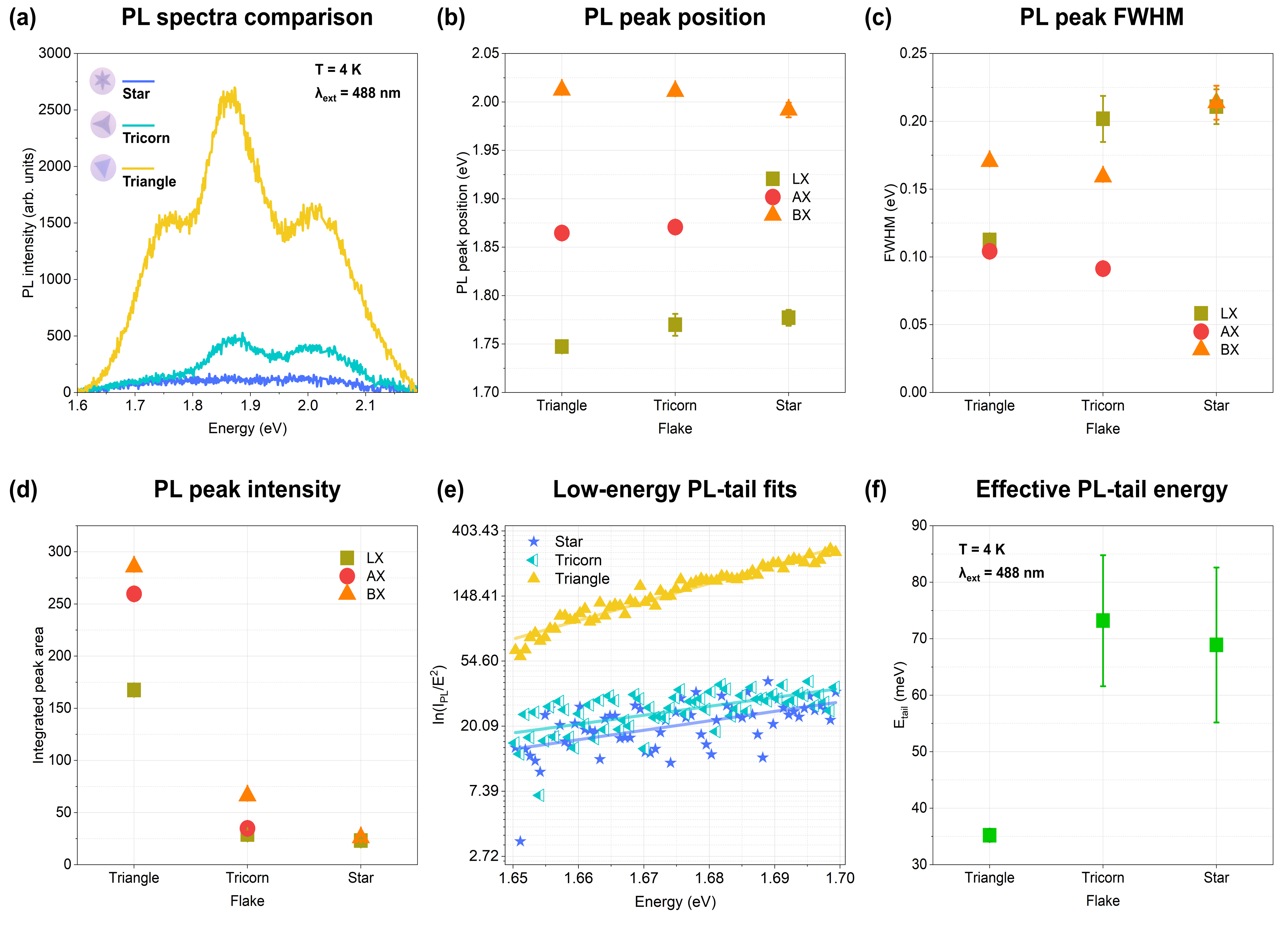}
    \caption{
        Photoluminescence spectra measured at 4~K under 488~nm excitation. (a) Comparison of the representative triangular, tricorn and star-shaped flakes. (b--d) Energies, full widths at half-maximum and integrated intensities of the fitted low-energy emission (LX), A-exciton-related (AX) and B-exciton-related (BX) contributions. Error bars correspond to one standard error of the fitted parameters. (e) Analysis of the low-energy PL emission tails. (f) Effective PL-tail energies obtained from the inverse fitted slopes. Error bars represent the uncertainties obtained from the fitting and, where not visible, are smaller than the data symbols.
    }
    \label{fig:pl_analysis}
\end{figure*}

The considerable modification of the vibrational properties with increasing relative V content raises the question of how the electronic properties of the flakes evolve with composition. Figure~\ref{fig:pl_analysis}a compares the PL spectra of the triangular, tricorn and star-shaped flakes measured at 4~K under 488~nm excitation. The integrated intensity decreases by more than an order of magnitude across different morphologies. A similar suppression of PL has previously been reported following V incorporation in \mos{} and has been associated with modifications of the electronic structure and the introduction of additional recombination pathways.\cite{Li2021Doping,Huang2026,Mangalassery2026}

The PL spectra of the triangular, tricorn and star-shaped flakes were analyzed using Gaussian functions to describe the three emission bands centered at approximately 1.75, 1.86 and 2.01~eV. The corresponding spectral fits are presented in Figure~S4 in the Supporting Information. 

Based on the energies and separation of the two higher-energy components, they are assigned to emission associated with the A and B excitons (AX and BX), which originate from optical transitions involving the spin--orbit-split valence bands near the $K$ and $K'$ valleys of \mos.\cite{Splendiani2010,Tonndorf2013,Zheng2023}The energy separation between AX and BX decreases slightly from 148~meV in the triangular flake to 140~meV in the tricorn, while both excitonic contributions are strongly suppressed in the star-shaped flake. The broad emission band at lower energy is labeled LX. The energies, widths and integrated intensities extracted from the spectral fits are shown in Figure~\ref{fig:pl_analysis}b--d and Table S1 in the Supporting Information.

Both the A- and B-exciton emissions progressively decrease with increasing V content, with the strongest PL quenching observed in the star-shaped flake (Figure~\ref{fig:pl_analysis}d). The A-exciton emission is more strongly affected, resulting in an increase in the relative contribution of the B-exciton to the overall PL emission, consistent with previous observations in V-containing \mos.\cite{Zheng2023} The considerable reduction in PL intensity, accompanied by comparatively small changes in the excitonic transition energies, suggests that V incorporation primarily modifies the exciton relaxation and recombination pathways, favoring nonradiative recombination.

Increasing V content also leads to a progressive blueshift and a considerable broadening of the low-energy (LX) emission. Its energetic separation from the A-exciton is substantially larger than that of the trion emission observed in the exfoliated \mos{} reference (Figures S3 in the Supporting Information). Together with its broad spectral profile, this points towards recombination involving localized electronic or excitonic states rather than conventional trion emission. Similar low-energy emission has been associated with defects and exciton localization in \mos{} and V-containing TMDs.\cite{Tongay2013,Bao2015,Li2021Doping,Mangalassery2026} The progressive broadening of the LX emission with increasing V content is consistent with a wider distribution of localized states arising from variations in the local chemical and structural environment.

\begin{figure*}[!t]
    \centering
    \includegraphics[
        width=\textwidth,
        height=0.72\textheight,
        keepaspectratio
    ]{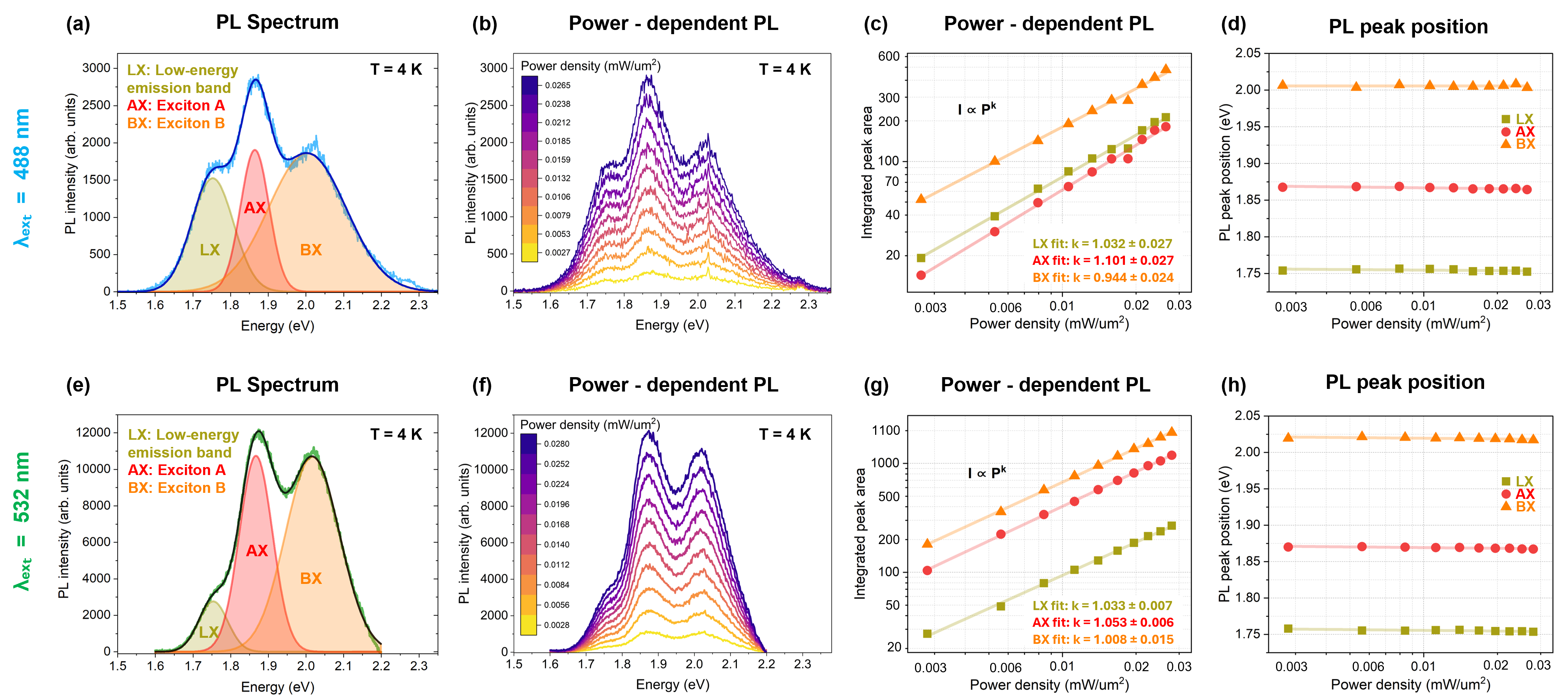}
    \caption{
        Excitation-power-dependent photoluminescence of a representative triangular V-containing flake at 4~K under (a--d) 488~nm and (e--h) 532~nm excitation. (a,e) Representative spectra and fitted LX, AX and BX contributions. (b,f) Evolution of the PL spectra with excitation power. (c,g) Integrated intensity of each fitted band as a function of estimated excitation power density on logarithmic axes. (d,h) Fitted peak energies as a function of excitation power density.
    }
    \label{fig:pl_power}
\end{figure*}

To investigate the nature of the low-energy emission, power-dependent PL measurements were performed on the representative triangular flake at 4~K under 488 and 532~nm excitation (Figure~\ref{fig:pl_power}). The integrated intensity of each spectral component was described by the power-law relation
\begin{equation}
I=CP^k,
\label{eq:power}
\end{equation}
where $P$ is the excitation power density, $C$ is a proportionality constant and $k$ is the power-law exponent related to the recombination mechanism.\cite{nielsen2026,nielsen2025} Under 488~nm excitation, the fitted exponents for LX, AX and BX are $1.032\pm0.027$, $1.101\pm0.027$ and $0.944\pm0.024$, respectively, while under 532~nm excitation the corresponding values are $1.033\pm0.007$, $1.053\pm0.006$ and $1.008\pm0.015$. The close-to-linear power dependence of all three emission bands is consistent with excitonic recombination.\cite{Kaplan2016}

All three emission bands show a slight redshift with increasing excitation power (Figure~\ref{fig:pl_power}d,h), consistent with band gap narrowing due to local laser-induced heating.\cite{Cadiz2022} The LX emission follows the same trend as the AX and BX emissions, rather than exhibiting the blueshift typically associated with the progressive filling of localized states.\cite{Suh2018} The combination of its nearly linear intensity dependence and the absence of a blueshift suggests that the localized states contributing to the LX emission remain below saturation within the investigated excitation power range.

To quantify the energetic disorder associated with V incorporation, the low-energy tails of the PL spectra measured under 488~nm excitation were analyzed over the same energy interval (1.65--1.70~eV), following the approach previously employed to investigate disorder in semiconductor materials:\cite{Bhattacharya2015,Wu2016,Linke2026}
\begin{equation}
\ln\!\left[\frac{I_{\mathrm{PL}}(E)}{E^2}\right]=a+\frac{E}{E_{\mathrm{tail}}},
\label{eq:tail}
\end{equation}
where $E_{\mathrm{tail}}$ is the characteristic energy describing the broadening of the low-energy PL tail, obtained from the inverse slope of the linear fit in Figure~\ref{fig:pl_analysis}e. Since the measurements were performed at 4~K, the contribution of thermal fluctuations is strongly suppressed, with the thermal energy ($k_{\mathrm{B}}T\approx0.34$~meV) being approximately two orders of magnitude smaller than the extracted tail energies. The measured broadening is therefore predominantly associated with static energetic disorder arising from variations in the local chemical and structural environment.

As shown in Figure~\ref{fig:pl_analysis}f, $E_{\mathrm{tail}}$ increases from 35~meV in the triangular flake to approximately 70~meV in the tricorn and star-shaped flakes, indicating a considerable increase in energetic disorder with V incorporation. This is consistent with the broadening of the LX emission and reflects a wider distribution of localized electronic states. A similar manifestation of compositional disorder was previously observed in $\mathrm{CuInSnS_4}$, where local structural distortions associated with cation disorder give rise to energetic fluctuations and the formation of localized excitonic states.\cite{Linke2026}

The increase in energetic disorder is consistent with the modifications observed by Raman spectroscopy, particularly the activation of disorder-sensitive phonon modes, the softening of the in-plane optical phonons and the emergence of in-plane anisotropy at higher V contents.

\subsection{Spatial Distribution of Structural and Electronic Properties}

\begin{figure*}[!t]
    \centering
    \includegraphics[
        width=\textwidth,
        height=0.75\textheight,
        keepaspectratio
    ]{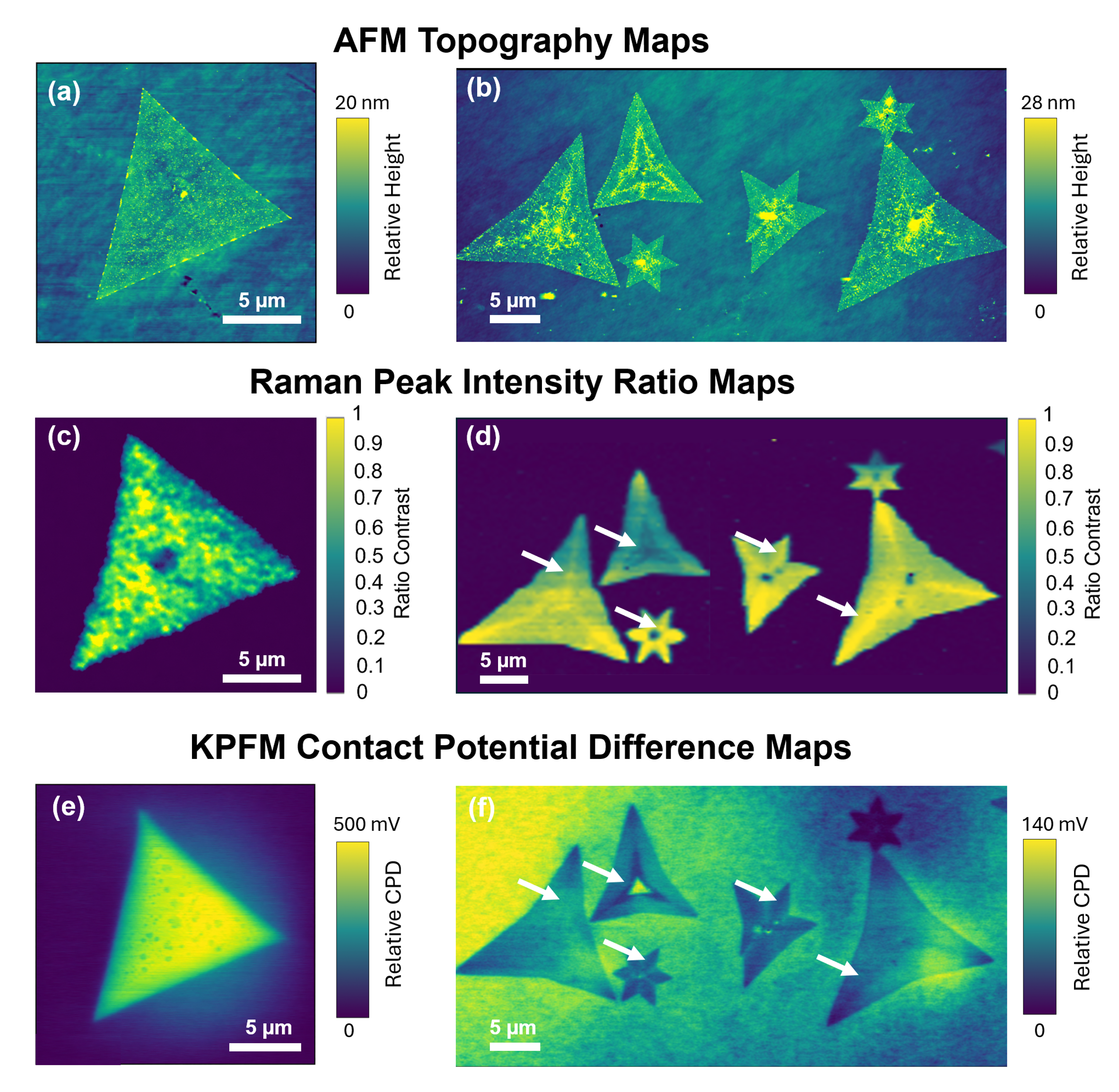}
    \caption{
       Spatially resolved AFM, Raman and KPFM characterization of an isolated triangular flake (left) and a region containing flakes of different morphologies (right). (a,b) AFM topography maps. (c,d) Raman intensity ratio maps measured with 532 nm excitation. (e,f) Relative contact potential difference (CPD) maps. Arrows indicate corresponding regions of spatial contrast in the different maps.
    }
    \label{fig:maps}
\end{figure*}

Having established the influence of V incorporation on the lattice dynamics and optoelectronic properties of the flakes, we now investigate the spatial variations in their structrual and electronic properties within individual flakes. Figure~\ref{fig:maps} presents a direct comparison of AFM topography, Raman spectroscopy and KPFM maps performed on the identical scan area.

The AFM height maps (Figure~\ref{fig:maps}a,b) show internal topographic variations, namely localized protrusions and directional variations in surface height extending from the center of the flakes towards their edges and tips. The latter are relatively weak in the isolated triangular flake, and more pronounced in the tricorn and star-shaped flakes. A representative AFM height profile of a tricorn flake shown in Figure S1, reveals an apparent thickness of approximately 3~nm, consistent with a few-layer structure.

To investigate whether these topographic variations are accompanied by local modifications of the lattice dynamics, the Raman maps were analyzed using the intensity ratio
\begin{equation}
R=\frac{I_{\mathrm{low}}}{I_{\mathrm{low}}+I_{E^1_{2g}}+I_{A_{1g}}},
\label{eq:ratio}
\end{equation}
where $I_{\mathrm{low}}$ corresponds to the integrated intensity in the 100--250~\wn{} spectral region, and $I_{E^1_{2g}}$ and $I_{A_{1g}}$ are the integrated intensities of the principal \mos{} Raman peaks. This ratio describes the relative contribution of the low-frequency phonons, including the disorder-activated Raman modes, to the combined intensitfy of the selected spectral regions. The resulting maps (Figure~\ref{fig:maps}c,d) show a spatially heterogeneous distribution of these vibrational contributions, with several internal patterns closely resembling those observed in the AFM topography maps, particularly in the tricorn and star-shaped flakes. 

The corresponding KPFM maps (Figure~\ref{fig:maps}e,f) show similar intra-flake heterogeneity in the contact potential difference (CPD). Several of these variations show spatial correspondence with features in the Raman intensity ratio maps, indicating that local variations in lattice dynamics are accompanied by changes in the electronic properties. Interestingly, the isolated triangular flake exhibits a higher CPD than the adjacent substrate, whereas most tricorn and star-shaped flakes exhibit the opposite contrast, i.e. predominantly lower CPD values relative to their local surroundings. This difference in flake-substrate CPD contrast may reflect changes in surface electronic properties associated with V incorporation, though contributions from varying flake–substrate interactions cannot be ruled out.

Of particular interest is the spatial correlation between the topographic, Raman and CPD variations, highlighted by the arrows in Figure~\ref{fig:maps}. The enhanced relative contribution of low-frequency Raman scattering in these regions, accompanied by modifications of the surface topography and the local CPD, suggests local variations in structural disorder and electronic properties that may be associated with an inhomogeneous distribution of V. The directional character of these intra-flake patterns, extending from the center towards the edges and tips of the flakes, suggests that the observed structural and electronic heterogeneity originates during crystal growth and may reflect preferential V incorporation along specific growth directions.

\subsection{Electrical Transport Properties}

\begin{figure*}[!t]
    \centering
    \includegraphics[width=\textwidth]{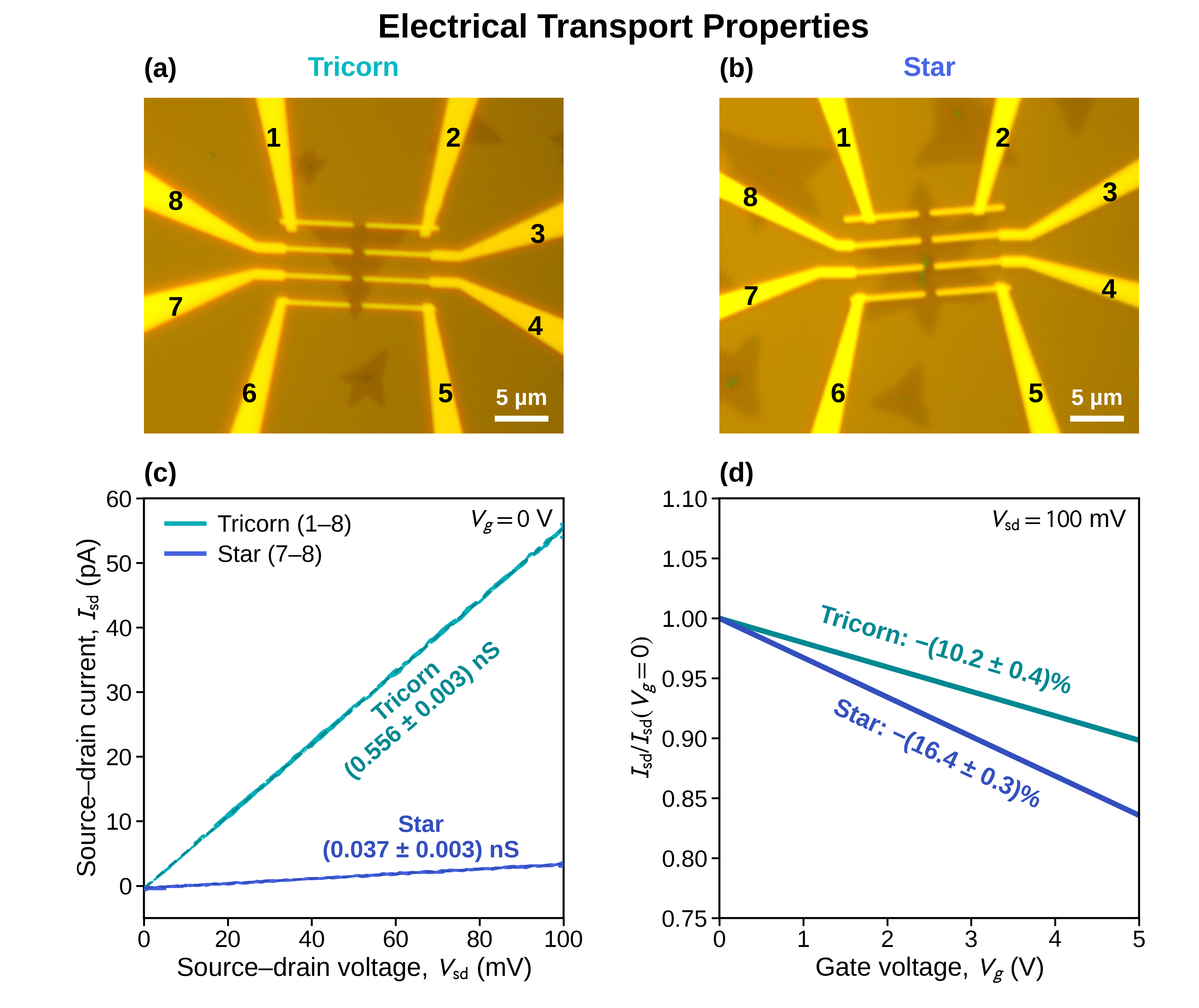}
    \caption{Electrical transport properties of representative V-containing
    MoS$_2$ flakes. (a,b) Optical microscopy images of the multi-electrode
    devices fabricated on tricorn and star-shaped flakes, respectively.
    (c) Dark two-terminal current--voltage characteristics of contact pairs
    1--8 (tricorn) and 7--8 (star) at $V_g=0$~V. (d) Normalized linear fits of the
    source--drain current as a function of gate voltage, measured at
    $V_{\mathrm{sd}}=100$~mV for the same contact pairs as in (c).
    Individual gate-voltage sweeps are provided in the Supporting Information.}
    \label{fig:electrical}
\end{figure*}

Having established the influence of V incorporation on the local structural and electronic properties of the flakes, we further investigated their electrical transport properties. Electrical measurements were performed on representative tricorn and star-shaped flakes using the multi-electrode device configurations shown in Figure~\ref{fig:electrical}a,b. Figure~\ref{fig:electrical}c compares the dark current--voltage characteristics measured at $V_g=0$~V between contacts 1--8 of the tricorn and 7--8 of the star, selected because of their approximately equal electrode separation. Linear fits to the current--voltage characteristics yield two-terminal conductances of $0.556\pm0.003$ and $0.037\pm0.003$~nS for the tricorn and star, respectively, where the uncertainties correspond to those of the fitted slopes. Despite the comparable electrode separation, the star exhibits an approximately 15-fold lower two-terminal conductance. This difference is consistent with the increased structural and energetic disorder revealed by Raman and PL spectroscopy, suggesting that V incorporation restricts charge transport. Since the measured conductance also depends on contact resistances and current-path geometry, the conductance ratio should not be interpreted as an intrinsic conductivity ratio.

The influence of V incorporation on the electronic properties is further reflected in the gate-voltage dependence of the source--drain current (Figure~\ref{fig:electrical}d). The normalized linear fits for the same contact pairs show a decrease in current with increasing positive gate voltage for both flakes, in agreement with acceptor-like field-effect behavior and the reported acceptor character of V in \mos{}.\cite{Zheng2023} Increasing the gate voltage from 0 to 5~V reduces the normalized current by $(10.2\pm0.4)$\% for the tricorn and $(16.4\pm0.3)$\% for the star, indicating a stronger relative gate response in the more V-rich flake despite its lower conductance. The gate-current measurements show that capacitive charging and possibly leakage or trapping may also contribute to the electrical response (as indicated in the Supporting Information), hence, the gate modulation alone does not establish the majority-carrier polarity. The individual current--voltage characteristics, gate-voltage sweeps, and additional electrical characterization are provided in the Supporting Information.

\section{Discussion}

The compositional, vibrational and optoelectronic properties of the investigated flakes show a strong interplay between V incorporation, crystal growth and the development of structural and electronic disorder. We find that V incorporation modifies the lattice dynamics of the entire material rather than simply introducing additional vibrational modes associated with crystalline VS$_2$ domains. The redistribution of phonon states involving both the metal and sulfur sublattices, the pronounced softening of the in-plane phonons and, particularly, the similar polarization dependence of the $V_3$ and \eg{} modes provide strong evidence for the formation of a Mo--V--S alloy. Interestingly, the calculated positive mixing energies indicate a thermodynamic driving force towards compositional segregation, suggesting that the formation of alloyed regions during CVD growth can coexist with the development of Mo-rich and V-rich regions within individual flakes.

Of particular interest is the emergence of in-plane anisotropy in a material whose pristine structure is characterized by hexagonal symmetry. While local symmetry breaking associated with substitutional disorder can average out over the volume probed by Raman spectroscopy, the pronounced angular dependence observed at higher V contents indicates the development of preferential in-plane vibrational responses. Furthermore, the different angular periodicities of the individual phonon modes suggest that V incorporation affects different vibrational motions through distinct modifications of the corresponding Raman tensors. Considering the directional structural and electronic inhomogeneities observed within the flakes, the emergence of anisotropy may be related not only to the overall amount of incorporated V but also to its preferential spatial arrangement and the associated directional lattice distortions established during growth.

The formation of the different morphologies can be discussed in terms of the influence of V on the thermodynamics and kinetics of crystal growth. In CVD-grown \mos{}, the relative stability and growth velocities of Mo-terminated and S-terminated zigzag edges, as well as armchair edges, depend strongly on the local chemical environment, precursor availability and the attachment and diffusion of growth species along the crystal edges.\cite{Dong2023} Miao et al.\cite{Miao2024} reported a morphological evolution similar to ours, from triangular to three-pointed star-shaped and eventually hexagram-shaped flakes with increasing V precursor supply. Their DFT calculations showed that V incorporation modifies the relative formation energies of different edge terminations, favoring Mo--S armchair edges over Mo-terminated zigzag edges and promoting branched growth. Although a different V precursor was employed in their study, similar modifications of edge energetics may account for the morphologies observed here. Faster growth towards the three principal tips relative to the intervening edges could explain the formation of tricorn flakes, while the development of additional branches along symmetry-related crystallographic directions could lead to the six-armed star morphology.

\begin{figure*}[!t]
    \centering
    \includegraphics[width=\textwidth]{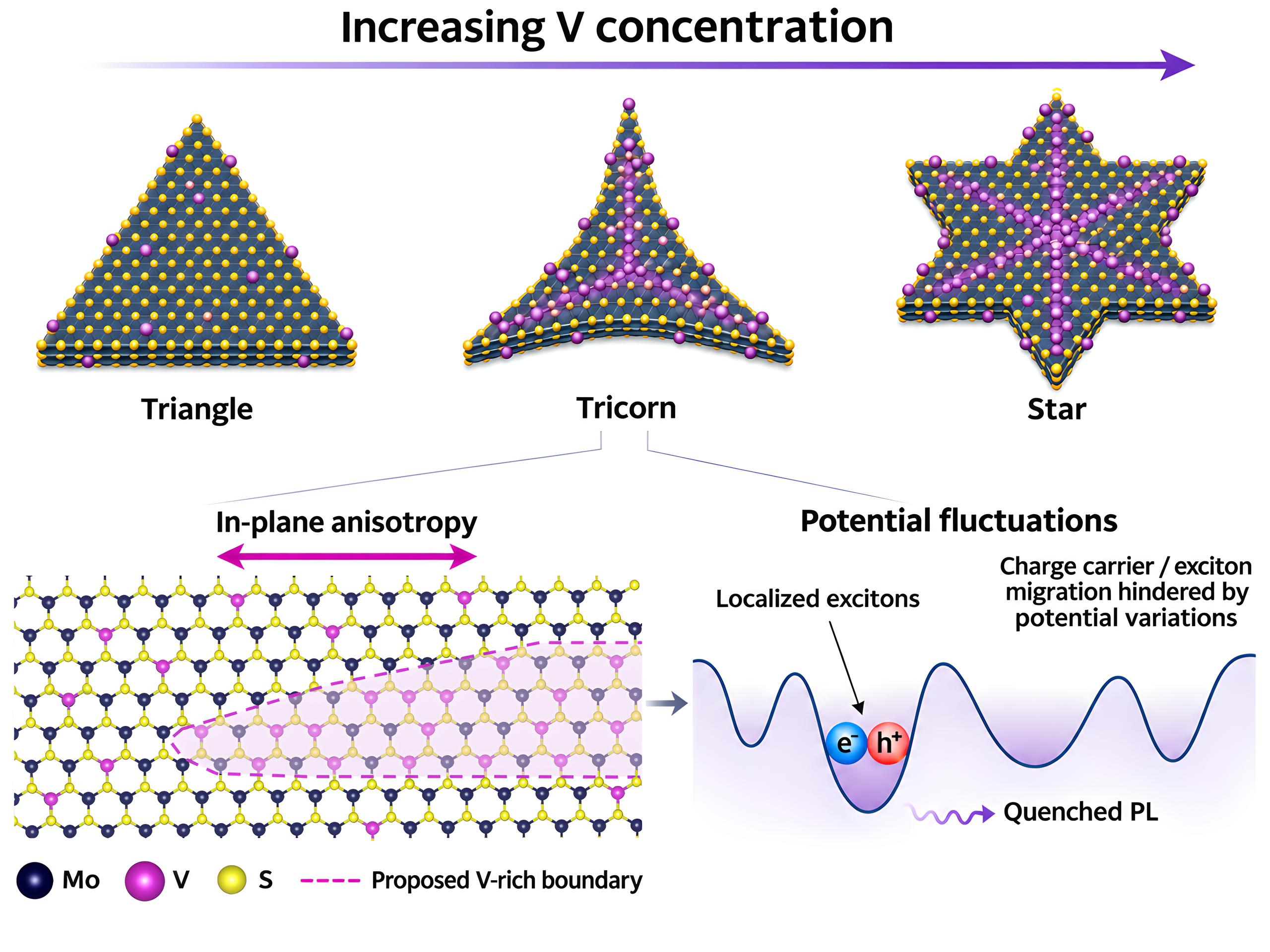}
    \caption{
    Schematic illustration of the relationship between V concentration,
    crystal morphology, and structural and electronic disorder in
    layered MoS$_2$. Increasing V concentration is associated with
    increasingly complex flake morphologies, from triangular to
    tricorn and six-armed star-shaped flakes. Preferential V
    incorporation at crystal edges and along selected crystallographic
    directions is proposed to give rise to compositional inhomogeneity
    and in-plane anisotropy. The associated local potential fluctuations
    may promote exciton localization, quenching of photoluminescence,
    and hindered charge carrier transport. The dashed lines indicate
    proposed V-rich internal boundaries.
    }
    \label{fig:mechanism}
\end{figure*}

In addition to modifying the relative growth velocities of different crystal edges, their atomic termination can also influence the local incorporation of V. Preferential incorporation of transition-metal dopants at S-terminated edges has previously been demonstrated in CVD-grown WS$_2$.\cite{Zhang2023spatial} An additional mechanism can be considered based on our previous work on WSe$_2$,\cite{Pathirage2023} where DFT calculations showed that substitutional V atoms incorporated during crystal growth facilitate the subsequent incorporation of additional V atoms through the basal plane by lowering the formation energy of V interstitials. These interstitials can subsequently rearrange into V-rich mirror twin boundaries. A similar mechanism in V-containing \mos{} could account for the directional structural and electronic inhomogeneities observed in Figure~\ref{fig:maps}, while the preservation of relatively Mo-rich crystalline regions could explain the prominence of the characteristic \mos{} Raman modes even at high relative V contents. In particular, the directional features, extending from the center of the flakes towards their edges and tips, observed in the KPFM maps indicate that these growth-induced structures are accompanied by local variations in surface potential, showing internal electrostatic inhomogeneities within individual flakes. The spatial correlation between these features and the modifications of the Raman spectra suggests a common origin associated with the preferential incorporation of V during crystal growth. The proposed interplay between V incorporation, crystal morphology,
the emergence of in-plane anisotropy, and the development of local
potential fluctuations is schematically illustrated in
Figure~\ref{fig:mechanism}.

The consequences of this spatially heterogeneous electronic environment are reflected in the excitonic and electrical transport properties of the flakes. The increasing energetic disorder and broadening of the low-energy PL emission point towards the development of a broader distribution of localized states, while the progressive quenching of excitonic emission suggests enhanced nonradiative recombination. Although the electrical measurements indicate a stronger acceptor-like gate response in the more V-rich star-shaped flake, its conductance is substantially lower than that of the tricorn. This suggests that the influence of V on charge carrier transport extends beyond its role as an acceptor dopant, with disorder-induced carrier localization, scattering and spatial variations in the electronic potential potentially counteracting the increase in hole concentration. Moreover, the directional electronic inhomogeneities shown by KPFM may favor or restrict charge transport along particular directions within the flakes. Nonuniform V distributions have previously been observed in CVD-grown \mos{} and shown to introduce compositional gradients within transistor channels.\cite{zhang2024insight} Such inhomogeneities are particularly relevant for device performance and reproducibility.

An important question arising from this work is whether the directional incorporation of V and the associated reduction of structural symmetry can be deliberately controlled to engineer anisotropic electronic and optoelectronic properties. Atomically resolved structural and compositional analysis, combined with electronic structure calculations, could establish the relationship between local V configurations, in-plane anisotropy and the formation of localized electronic states. Direction- and temperature-dependent transport measurements, complemented by time-resolved optical spectroscopy, could further show the influence of these configurations on carrier transport, exciton localization and recombination dynamics. These investigations would establish whether growth-induced compositional inhomogeneities, rather than being solely detrimental to device performance, could be exploited to introduce preferential functional directions into otherwise hexagonal two-dimensional semiconductors.

\section{Conclusions}

In this work, we demonstrate how V incorporation influences crystal morphology, lattice symmetry, and the optoelectronic properties of CVD-grown \mos{}. Increasing V content favors the formation of increasingly complex morphologies, from triangles to tricorns and six-armed stars. The combination of Raman spectroscopy, polarization-dependent measurements and DFT calculations provides strong evidence for the formation of a Mo--V--S alloy, characterized by the emergence of structural disorder and in-plane anisotropy. These modifications are leading to increased energetic disorder, exciton localization and quenching of excitonic emission, as well as reduced electrical conductance despite a stronger acceptor-like gate response.

Spatially resolved Raman, AFM and KPFM measurements show directional structural and electronic inhomogeneities within individual flakes, suggesting that preferential V incorporation during growth may influence both the external crystal morphology and internal distribution of disorder. This work highlights the importance of controlling both the concentration and spatial arrangement of incorporated elements, opening perspectives for engineering anisotropic electronic and optoelectronic properties in otherwise hexagonal two-dimensional semiconductors.

\section{Methods}

\subsection{Synthesis of V-Containing \mos{} Flakes}

V-containing \mos{} flakes were grown on SiO$_2$/Si substrates by atmospheric-pressure chemical vapor deposition (APCVD) using a two-zone tubular furnace. Molybdenum trioxide (MoO$_3$), sodium metavanadate (NaVO$_3$, 20~mg), and elemental sulfur (200~mg) were used as the Mo, V, and S precursors, respectively. 

The metal precursors were placed in an alumina boat in the growth zone, with the substrates positioned face-down above the boat, while sulfur was placed in a separate alumina boat upstream. The growth and sulfur zones were heated to 725 and 300~$^\circ$C, respectively. Growth was performed for 10~min under an Ar/H$_2$ carrier-gas flow of 50~sccm, followed by rapid cooling to room temperature. Further details of substrate preparation and growth conditions are provided in the Supporting Information.

Pristine \mos{} flakes were prepared by mechanical exfoliation of a commercially available bulk 2H-\mos{} single crystal (HQ Graphene) onto SiO$_2$/Si substrates. Flakes of different thicknesses were identified by optical microscopy, and their layer number was determined from the characteristic Raman modes. A bilayer \mos{} flake was selected as a reference for the Raman and PL measurements.

\subsection{Raman Spectroscopy}

Raman measurements were performed using a WITec
alpha300R confocal microscope with a UHTS300 spectrograph,
an 1800~lines~mm$^{-1}$ grating, and a cooled
CCD detector.
Spectra were acquired at 4~K under 532~nm excitation using an attocube objective (69.44$\times$, NA = 0.82), with an estimated laser spot diameter of approximately 1~$\mu$m and a laser power of 1~mW.
Polarization-dependent 
measurements were performed
at room temperature using 532~nm excitation
and a 100$\times$ objective (NA = 0.90) with an estimated laser spot diameter of approximately 1~$\mu$m and a laser power of 0.3~mW.
The polarizer and analyzer were rotated together
from $-90^\circ$ to $+90^\circ$ in $15^\circ$
steps, keeping parallel or crossed configurations.
Spatial maps were measured at room temperature
using 532~nm excitation.
Spectra were background-corrected and calibrated
using the substrate Si peak.
Full measurement conditions, data processing,
fitting procedures, and uncertainty calculations
are provided in the Supporting Information.

\subsection{Photoluminescence Spectroscopy}

Photoluminescence measurements were performed at 4~K using the WITec system described above, equipped with an attocube LT-APO objective (69.44$\times$, NA = 0.82), providing an estimated laser spot diameter of approximately 1~$\mu$m for both 488 and 532~nm excitation wavelengths, a 150~lines~mm$^{-1}$ grating, and a cooled CCD detector. Spectra used for comparison were acquired under 488~nm excitation. The background was subtracted in Origin using selected points connected by a spline. The spectra of the triangular and tricorn flakes were fitted with three Gaussian components (LX, AX, and BX), while the star-shaped flake was fitted with two components (LX and BX). Power-dependent measurements were performed on a triangular flake using 488 and 532~nm excitation. The integrated PL intensity was fitted using $I = CP^k$, where $k$ was obtained from a linear fit on logarithmic axes. The low-energy PL tails were analyzed between 1.65 and 1.70~eV. Uncertainties are reported as $1\sigma$ standard errors from the fits. Additional details on the acquisition conditions, data processing, fitting procedures, and tail analysis are provided in the Supporting Information, together with measurements of the pristine MoS$_2$ reference.

\subsubsection{Atomic Force Microscopy and Kelvin Probe Force Microscopy}

AFM and KPFM measurements were performed using a Dimension Icon microscope (ICON 3, Bruker) on Si/SiO$_2$-supported flakes. Contact potential difference (CPD) maps were acquired in PeakForce KPFM mode using conductive PFQNE-AL probes (Bruker, 300 kHz resonance frequency, nominal spring constant 0.8 N m1–, highly doped silicon tip with a nominal radius of 5 nm) and a dual-pass procedure with a lift height of 30~nm. Measurements were conducted at room temperature in ambient air. Data were processed using Gwyddion 2.67.\supercite{Necas2012} Flake heights were evaluated from topographic line profiles, and each KPFM map was referenced to its minimum CPD to display intrasample relative potential variations. Acquisition settings and processing details are provided in the Supporting Information.

\subsection{Energy-Dispersive X-ray Spectroscopy}

The morphology and elemental composition of the flakes were investigated using a Zeiss Gemini 450 scanning electron microscope (SEM) equipped with an energy-dispersive X-ray spectroscopy (EDS) detector. EDS measurements were performed at an accelerating voltage of 7~kV and a beam current of 500~pA. The accelerating voltage was selected as an optimal compromise between obtaining sufficient excitation of the characteristic V X-ray emission lines and minimizing electron-beam-induced damage to the flakes, which was observed at higher accelerating voltages. Point measurements were collected at five different positions on each flake, and the resulting values were averaged to obtain a representative composition for each flake. Eight flakes were analyzed for each morphology (triangle, tricorn, and star), resulting in a total of 24 flakes.

The elemental composition was estimated from the characteristic X-ray signals of V, Mo, and S. Due to the significant overlap between the Mo L$\alpha$ and S K$\alpha$ emission lines, reliable determination of the absolute elemental composition was limited. The EDS-derived vanadium composition percentages were therefore treated as semi-quantitative estimates and used to compare the relative V content across the three morphologies.

\subsection{Electrical Characterization}

Metal electrodes contacting individual V-containing \mos{} flakes were fabricated by electron-beam lithography (EBL), followed by metal deposition and lift-off. A bilayer resist consisting of PMMA 50K and PMMA 950K, each approximately 100~nm thick, was spin-coated onto the samples. Electrode patterns with a nominal width of 500~nm and vertical and horizontal spacings of 1 and 2~$\mu$m, respectively, were aligned with the preselected flakes. Following exposure, the resist was developed in a mixture of methyl isobutyl ketone (MIBK) and isopropanol (IPA) (1:3, v/v). Subsequently, 5~nm of Cr and 45~nm of Au were deposited by electron-beam evaporation, followed by lift-off in acetone and rinsing with IPA. Electrical measurements were performed in a two-terminal configuration using different contact pairs, while the remaining electrodes were electrically floating. The Si substrate, separated from the flakes by a 285~nm SiO$_2$ layer, served as the back gate. Current--voltage characteristics were acquired at $V_g=0$~V over a source--drain voltage range of 0--100~mV. Gate-dependent measurements were performed at a constant source--drain voltage of 100~mV by sweeping the gate voltage from 0 to 5~V and back, while simultaneously monitoring the gate current. Additional bias-reversal and illumination-dependent measurements are presented in the Supporting Information.

\section*{Computational Methods}
The density-functional theory calculations are carried out using VASP (Vienna Ab initio Simulation Package) \cite{Kresse1996, PhysRevB.54.11169} with projector-augmented wave method \cite{PhysRevB.50.17953}, and PBE exchange-correlation functional \cite{pbe}. The plane wave cutoff is set to $520$ eV. The Brillouin zone was sampled using a $\Gamma$-centered $18\times18\times1$ k-point mesh for the unit cell, with the k-point density scaled accordingly for larger supercells. 
The energy convergence criteria between consecutive steps were set to
$10^{-8}$~eV for the self-consistent electronic loop and $10^{-5}$~eV
for ionic relaxation. Structures were considered fully relaxed when
the residual forces on all atoms were below 2~meV/\AA{}.

The alloy structures were evaluated using three computational schemes: non-spin-polarized, spin-polarized, and spin-polarized +$U$. The Hubbard correction was implemented using the Dudarev formulation \cite{dudarev1998electron}, with an effective interaction $U_{\mathrm{eff}}=U-J=3.0$~eV applied to the V $3d$ states. No Hubbard correction was applied to Mo or S. The SQS calculations used a $\Gamma$-centered $3\times3\times1$ $k$-point mesh.

Chemical disorder in \ce{Mo_{1-x}V_xS2} was represented using special quasirandom structures (SQS) generated with the \texttt{icet} package \cite{aangqvist2019icet}. The starting \ce{MoS2} monolayer had in-plane lattice parameters $a=b=3.1903$~\AA\ and an out-of-plane cell length of $c=14.8790$~\AA. A $6\times6\times1$ supercell containing $108$ atoms was constructed, with substitutional disorder restricted to the metal sublattice. Eleven compositions were considered, $x=n/12$ with $n=1,\ldots,11$, corresponding to V fractions from approximately $0.083$ to $0.917$.

The mixing energy per formula unit was calculated as
\begin{equation}
\Delta E_{\mathrm{mix}}(x)
=\frac{E_{\mathrm{SQS}}(x)}{36}-(1-x)E_{\ce{MoS2}}-xE_{\ce{VS2}},
\end{equation}
where $E_{\mathrm{SQS}}(x)$ is the total energy of the 108-atom alloy supercell, and $E_{\ce{MoS2}}$ and $E_{\ce{VS2}}$ are the energies per formula unit of the pure reference structures. The reference energies were calculated using the same spin treatment and Hubbard parameters as the corresponding alloy calculations.
Energies extrapolated to zero smearing were used.

The temperature-dependent mixing free energy was estimated by combining the DFT mixing energy with the ideal configurational entropy of Mo/V mixing on the metal sublattice:
\begin{equation}
\Delta G_{\mathrm{mix}}(x,T)
=
\Delta E_{\mathrm{mix}}(x)
-
T\Delta S_{\mathrm{conf}}(x),
\end{equation}
\begin{equation}
\Delta S_{\mathrm{conf}}(x)
=
-k_{\mathrm{B}}
\left[x\ln x+(1-x)\ln(1-x)\right].
\end{equation}
Both quantities are expressed per formula unit, corresponding to one metal site. Mixing energies were linearly interpolated between the calculated compositions to construct the free-energy curves. Spin-polarized PBE+$U$ was adopted for subsequent calculations, and compositions $x=1/6$, $1/4$, $3/4$, and $5/6$ were selected for vibrational analysis.

We used the Phonopy package \cite{Togo2015} to determine the force constants and obtain phonon eigenmodes and dispersions.

\section{Acknowledgments}

D.D. gratefully acknowledges the support of European Union’s Erasmus+ programme through Politecnico di Torino, Italy; the Initiative d’Excellence (IDEX) scholarship awarded by Université Paris-Saclay, France; and the financial support provided by Collegio Universitario di Torino Renato Einaudi, Italy. M.D. thanks the financial support of the Zonta Career Fund. M.B., C.Z., and H.-P.K. thank CSC–IT Center for Science Ltd. for generous grants of computer time. J.S.A. thanks the funding from the European Union’s Horizon Europe research and innovation program: LUMINOSITY, grant agreement No 101147653. AD acknowledges ANRF (SERB), Dept. of Science and Technology (DST), and Govt. of India for financial support through the project SERB/F/10090/2021-2022. M. Cihova acknowledges funding from the Swiss National Science Foundation under the Ambizione grant agreement No. PZ00P2 216383.

\section{Author Contributions}

M.D., A.D., and A.K.Y. conceived the project.
M.D. coordinated and supervised the project.
A.K.Y. synthesized the CVD-grown samples.
D.D. prepared the exfoliated samples, performed the Raman and PL
measurements, analyzed the data, prepared the figures, and wrote
the first draft of the manuscript.
D.D. and N.W. performed the polarization-dependent Raman measurements. D.D. and I.S. designed and fabricated devices and performed the electrical characterization and analysis. 
P.A. performed the compositional analysis.
M.B., C.Z. and H.P.K performed the DFT calculations. J.A. did TOF-SIMS measurements and analysis.
M. Cihova performed the AFM and KPFM measurements.
M. Calame, I.S., and A.D. contributed to project supervision.
All authors contributed to the interpretation of the results
and the revision of the manuscript.

\section{Supporting Information}

Additional details on sample synthesis and experimental characterization; AFM height profiles and ToF-SIMS analysis; Raman spectral processing and integration procedures; PL spectra, fitting parameters, and low-energy emission tail analysis; AFM and KPFM acquisition and data processing; first-principles calculations of mixing energies, phonon dispersions, phonon densities of states, and vibrational mode symmetry assignments are given in the Supporting Information.

\printbibliography

\end{document}

\maketitle

\section{Synthesis, Morphology and Elemental Characterization}

\subsection{Atmospheric-Pressure Chemical Vapor Deposition}

Prior to growth, the SiO$_2$/Si substrates were cleaned by sonication in acetone for 10~min, followed by sequential sonication in isopropanol and deionized water, drying under nitrogen flow, and UV--ozone treatment. The two-zone furnace was equipped with a quartz tube with an inner diameter of 40~mm. The MoO$_3$, NaVO$_3$ and S powders were placed in separate alumina boats in the growth and upstream zones, respectively.

The tube was evacuated to approximately $10^{-2}$~mbar, refilled to atmospheric pressure with Ar/H$_2$, and purged at 100~sccm for 15~min. The growth zone was heated at 15~$^\circ$C~min$^{-1}$. Heating of the sulfur zone commenced after 28~min at the same ramp rate. The precursor amounts, growth temperatures, gas flow and growth duration are specified in the Methods section of the main manuscript.

\subsection{Flake Thickness}

\begin{figure}[H]
\centering
\includegraphics[width=0.9\textwidth,height=0.68\textheight,keepaspectratio]{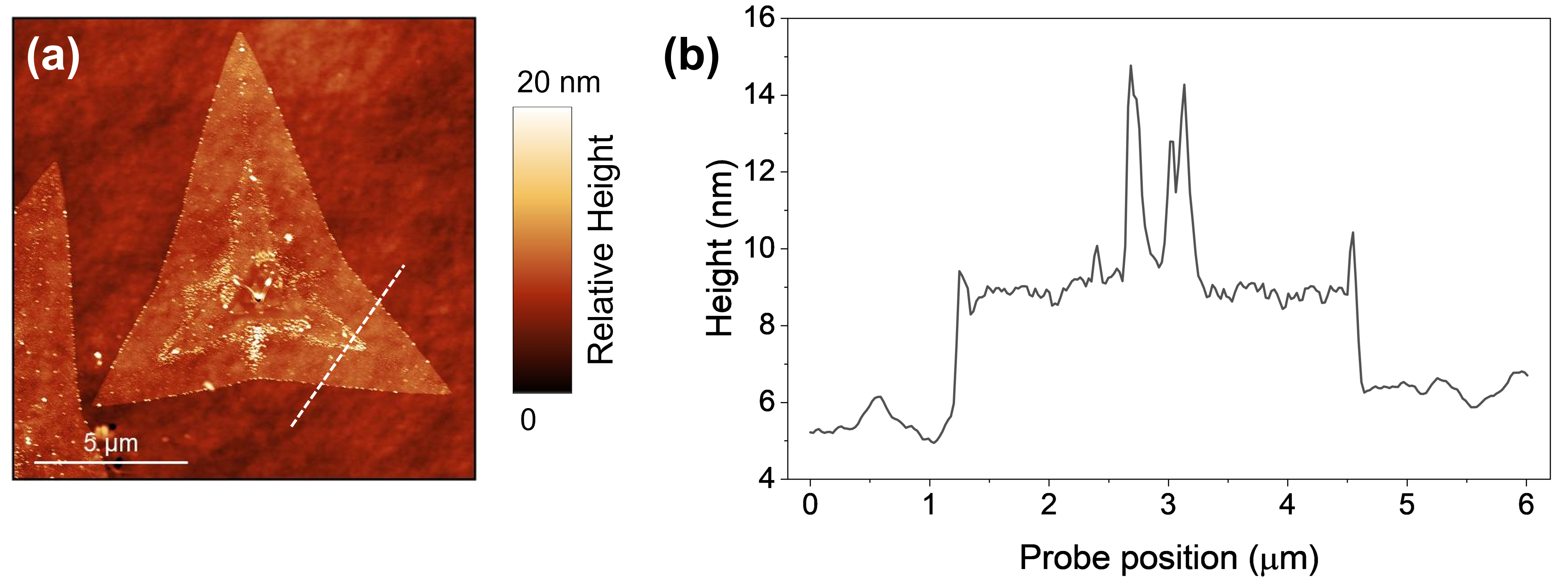}
\caption{AFM height analysis of a representative tricorn flake. (a) Topographic image indicating the position of the line profile. (b) Corresponding height profile across the flake and adjacent substrate.}
\label{fig:afm_profile}
\end{figure}

The apparent flake thickness was evaluated from the difference between the flake height and the adjacent substrate, excluding localized protrusions. The representative profile of a tricorn flake gives step heights of approximately 3.5 and 2.7~nm at its two edges (Figure~\ref{fig:afm_profile}). A constant height offset of 26~nm was subtracted for the visualization of the profile and image, without changing the measured height differences.

\subsection{Time-of-Flight Secondary Ion Mass Spectrometry}

\begin{figure}[H]
    \centering
    \includegraphics[width=0.96\textwidth,height=0.76\textheight,keepaspectratio]{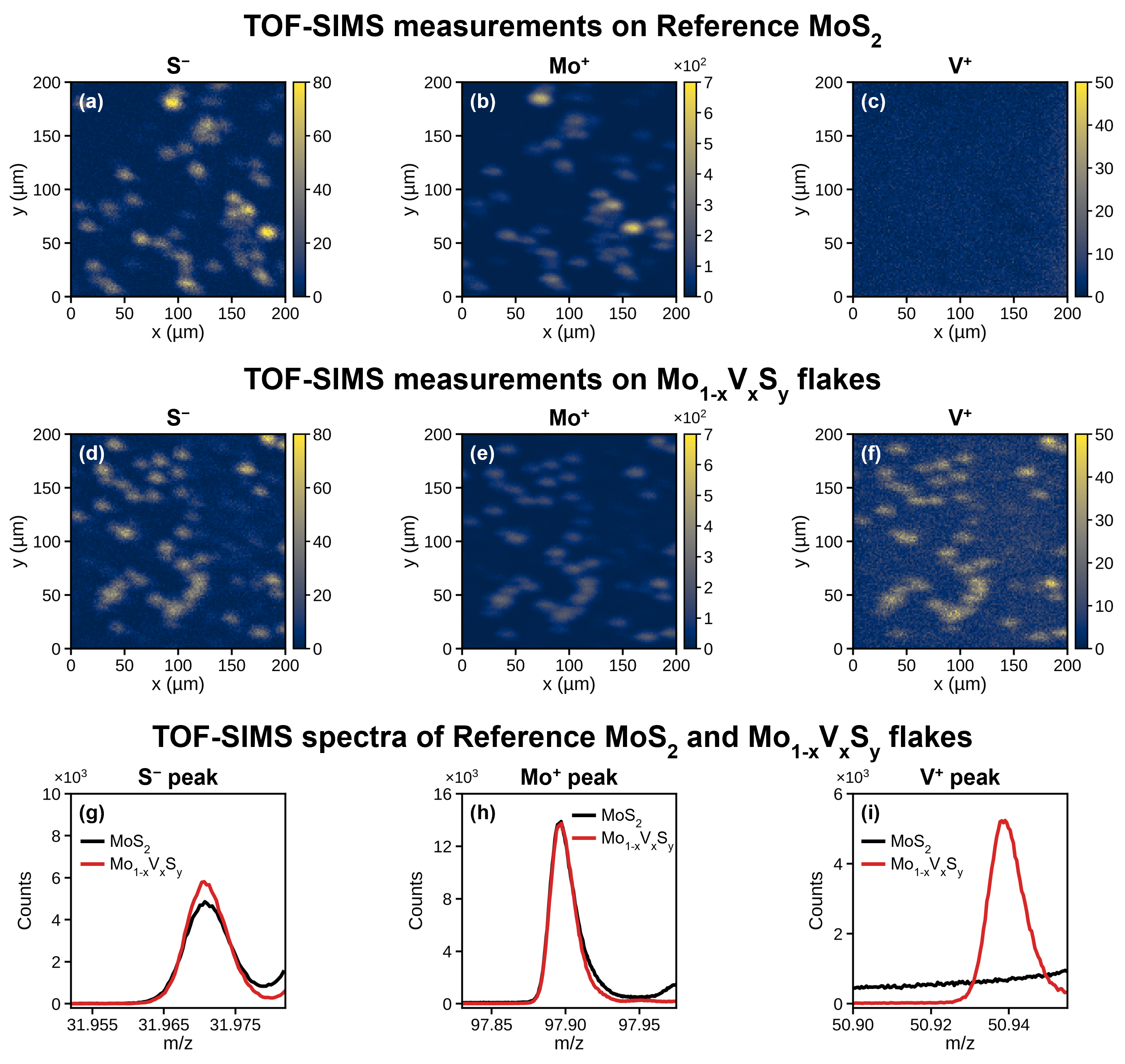}
    \caption{ToF-SIMS characterization of reference \mos{} and V-containing flakes. (a--c) $^{32}$S$^-$, $^{98}$Mo$^+$ and $^{51}$V$^+$ signal intensity maps of the reference. (d--f) Corresponding maps of the V-containing sample. (g--i) Mass spectra integrated over the mapped areas for the reference (black) and V-containing sample (red).}
    \label{fig:tof_sims}
\end{figure}

Surface mapping measurements were performed using a time-of-flight
secondary ion mass spectrometer (ToF-SIMS V, ION-TOF).
A 25~keV Bi$_3^+$ primary ion beam with a current of 0.35~pA
was used to analyze the reference and V-containing samples over
areas of $200\times200$~$\mu$m$^2$ with a spatial sampling of
$128\times128$ pixels. The acquisition times were 60~min in
positive-ion mode for Mo$^+$ and V$^+$ and 20~min in negative-ion
mode for S$^-$. Mass spectra were obtained by summing the signals
over all pixels without intensity normalization
(Figure~\ref{fig:tof_sims}). The characteristic signals were
assigned to $^{32}$S$^-$, $^{98}$Mo$^+$, and $^{51}$V$^+$.

The similar Mo$^+$ intensities and the acquisition-dependent difference in S$^-$ intensities illustrate the importance of matrix-dependent secondary-ion yields.\supercite{Seah2018} The maps and mass spectra were therefore used to verify the presence of V rather than to quantify the alloy stoichiometry.

\section{Raman Measurements and Data Analysis}

\subsection{Acquisition Parameters}

The Raman comparison spectra at 4~K were recorded with three accumulations of 60~s each. For the room-temperature polarization series, the integration time was 10~s per accumulation, with three accumulations for the V-containing flakes and two for the exfoliated reference. Each parallel series contained 13 spectra, whereas each crossed series contained 14 spectra, including two measurements at $0^\circ$ before and after resetting the analyzer. Both measurements were retained.

Spatial Raman maps of the isolated triangle were acquired over a $20\times16$~$\mu$m$^2$ area with $60\times60$ pixels and an integration time of 0.5~s per pixel. The flake cluster was mapped over a nominal area of $60\times30$~$\mu$m$^2$ with $180\times90$ pixels and a 10~s integration time per pixel. The excitation wavelengths and optical configurations are specified in the main text.

\subsection{Spectral Processing and Integration Windows}

The Raman-shift axis was calibrated using the Si substrate peak at 520~\wn. For each polarization series, the Si peak position was obtained from a Lorentzian fit to the angle-averaged spectrum, and the resulting correction was applied to all spectra in the series. Cosmic-ray artifacts were removed and backgrounds were subtracted by asymmetric least squares ($\lambda=10^6$, $p=0.002$), except for the reference polarization series ($\lambda=10^5$, $p=0.001$, 30 iterations). No spectral smoothing was applied. Comparison spectra were normalized to the integrated Si peak; polarization series were not intensity-normalized. Peak positions in the comparison spectra were determined from the spectral maxima.

Raman intensities were calculated by trapezoidal integration over fixed spectral windows for each polarization series. For the exfoliated reference, the \eg{} and \ag{} windows were 377--388 and 401--415~\wn, respectively; for the triangular flake, the corresponding windows were 379--390 and 395--413~\wn. For the tricorn and star-shaped flakes, the windows were 371--383.5~\wn{} (\eg{}), 384.5--392.5~\wn{} ($V_3$), 395--411.5~\wn{} (\ag{}) and 196--250~\wn{} (LA($M$)).

\subsection{Spatial Raman Map Processing}

Spatial Raman maps were processed in MATLAB. For both maps, the low-frequency region was integrated between 100 and 250~\wn. The \eg{} and \ag{} integration windows were 375--385 and 400--410~\wn{} for the isolated triangle, and 376.5--381.5 and 397--407~\wn{} for the cluster map. The ratio was calculated using the definition given in the main text.

For the triangle map, a Raman-shift correction of $-5$~\wn{} was applied. A second-order polynomial background was fitted using low-intensity regions centered at 80, 280, 330, 490, 570, 680, 900 and 1050~\wn. The spectra were normalized line by line using the integrated substrate Si signal (510--530~\wn), with the same normalization factor applied to all spectra within each line. The intensities were obtained by trapezoidal integration. The intensity ratio compares the relative low-frequency Raman contribution and is not calibrated as an absolute local V concentration.

\section{Additional Photoluminescence Analysis}

\subsection{Acquisition Parameters and Spectral Fitting}

Comparison PL spectra at 4~K were acquired under 488~nm excitation with an integration time of 30~s per accumulation (two accumulations for the V-containing flakes and three for the reference). The estimated excitation spot diameter was 5~$\mu$m. 

The comparison spectra were fitted by nonlinear least squares in SciPy over 1.60--2.20~eV using the supplied photon-energy axis. Lorentzian components of independent widths were used for the TX and AX emissions of the reference bilayer, and a Gaussian for BX. The TX peak lies 33.4~meV below AX, consistent with trion emission.\supercite{Mak2013} The overlapping TX and AX components were also fitted with equal widths; their summed integrated intensity changes by less than 1\% between the two fitting approaches.

\begin{figure}[H]
\centering
\includegraphics[width=0.96\textwidth,height=0.73\textheight,keepaspectratio]{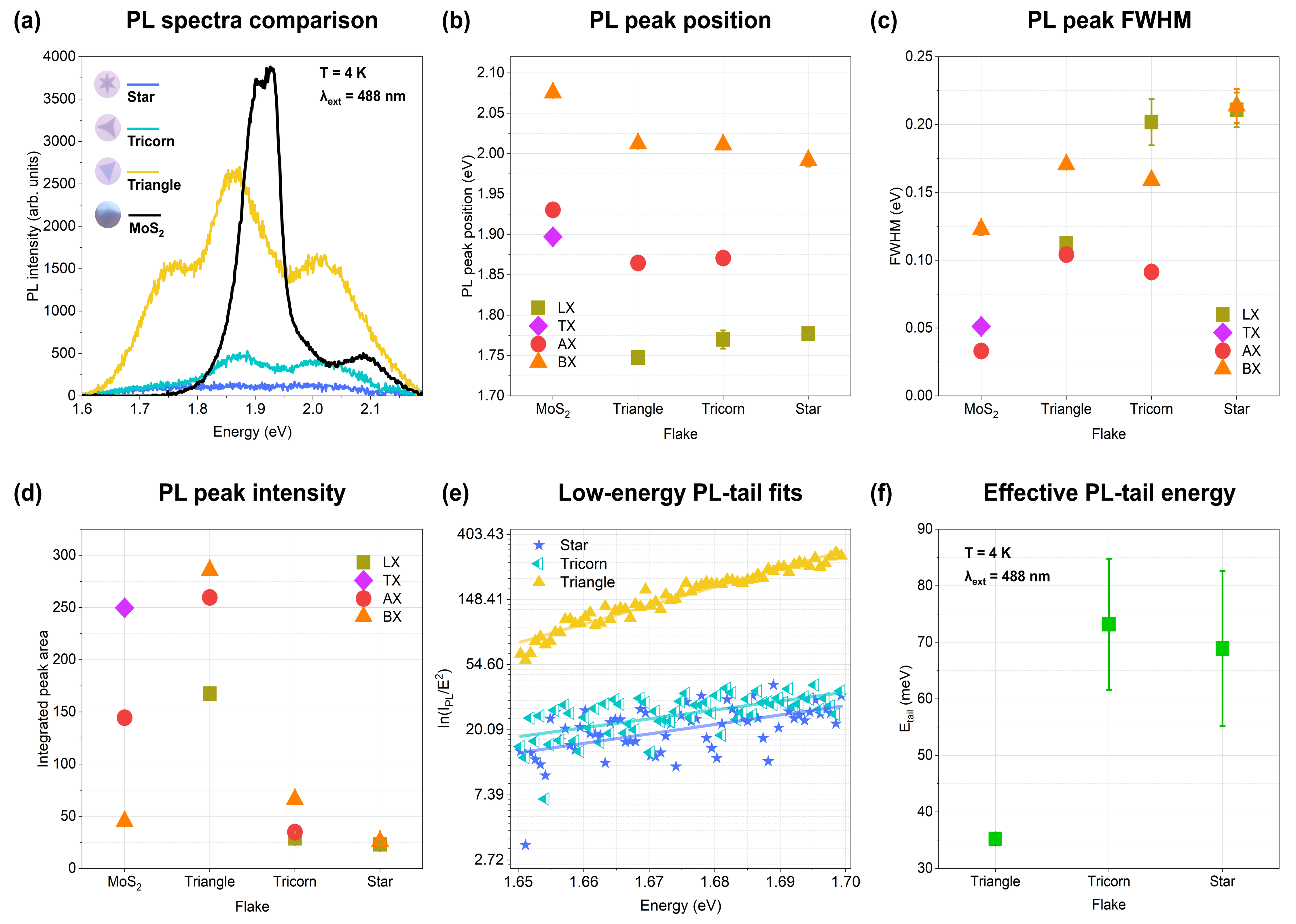}
\caption{Comparison of the low-temperature PL response of exfoliated \mos{} and triangular, tricorn and star-shaped V-containing flakes (4~K, 488~nm excitation). (a) PL spectra. (b--d) Fitted peak energies, full widths at half-maximum (FWHM) and integrated intensities. TX, AX and BX denote trion-, A-exciton- and B-exciton-related emission, respectively; LX denotes the broad low-energy emission. (e,f) Low-energy PL-tail analysis of the V-containing flakes.}
\label{fig:pl_analysis_REF}
\end{figure}

\begin{figure}[H]
\centering
\includegraphics[width=0.96\textwidth,height=0.67\textheight,keepaspectratio]{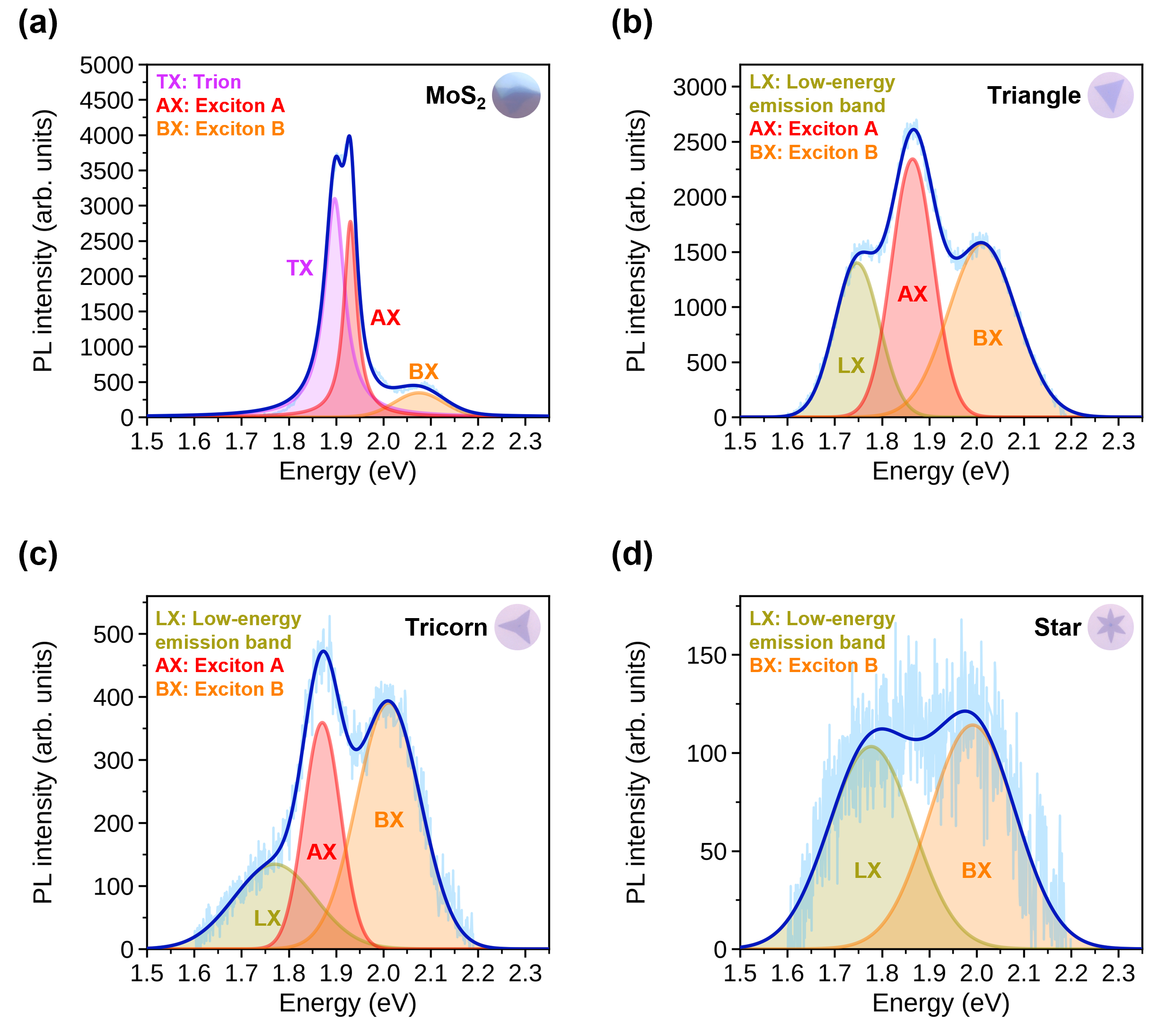}
\caption{Fits of the PL spectra of (a) exfoliated bilayer \mos{} and (b) triangular, (c) tricorn and (d) star-shaped V-containing flakes. The experimental spectra, individual fitted components and their sums are shown.}
\label{fig:si_pl_fitting}
\end{figure}

The V-containing spectra were fitted with Gaussian profiles. Three components (LX, AX and BX) were resolved in the triangle and tricorn, whereas the broad emission from the star was described by two fitted components (LX and BX). The absence of an independently resolved AX component in this fit does not imply that the A-exciton transition is absent. Figures~\ref{fig:pl_analysis_REF} and \ref{fig:si_pl_fitting} show the comparison with the reference and the individual fits, respectively. The fitted peak parameters are listed in Table~\ref{tab:pl_fit_parameters}.

\begin{table}[H]
\centering
\caption{Parameters extracted from the PL spectra measured at 4~K under 488~nm excitation. Uncertainties represent one standard error of the fits. The reference intensities include the factor-of-two scaling described above.}
\label{tab:pl_fit_parameters}
\begin{tabular}{llccc}
\toprule
Sample & Peak & Energy (eV) & FWHM (meV) & Area (arb.\ units$\cdot$eV) \\
\midrule
Reference \mos{} & TX & $1.8970\pm0.0003$ & $51.3\pm0.6$ & $249.84\pm4.86$ \\
 & AX & $1.9304\pm0.0002$ & $33.2\pm0.7$ & $144.52\pm4.44$ \\
 & BX & $2.0753\pm0.0018$ & $123.0\pm4.6$ & $45.02\pm1.44$ \\
\midrule
Triangle & LX & $1.7473\pm0.0009$ & $112.5\pm1.4$ & $167.48\pm2.82$ \\
 & AX & $1.8647\pm0.0004$ & $104.2\pm1.2$ & $259.79\pm4.64$ \\
 & BX & $2.0123\pm0.0009$ & $170.5\pm1.8$ & $285.61\pm3.03$ \\
\midrule
Tricorn & LX & $1.7699\pm0.0113$ & $201.8\pm17.0$ & $28.90\pm3.43$ \\
 & AX & $1.8708\pm0.0008$ & $91.4\pm2.9$ & $34.94\pm2.83$ \\
 & BX & $2.0110\pm0.0012$ & $159.1\pm2.5$ & $66.12\pm1.11$ \\
\midrule
Star & LX & $1.7772\pm0.0082$ & $210.8\pm12.8$ & $23.15\pm2.13$ \\
 & BX & $1.9917\pm0.0076$ & $213.8\pm12.5$ & $25.98\pm2.16$ \\
\bottomrule
\end{tabular}
\end{table}

\subsection{Excitation-Power-Dependent PL}

The nominal fiber power was varied from 0.1 to 1.0~mW in 0.1~mW increments. The average power density was estimated from the power delivered to the sample, $P_{\mathrm{sample}}$, and the spot diameter $d=5$~$\mu$m:
\begin{equation}
P=\frac{P_{\mathrm{sample}}}{\pi(d/2)^2}.
\end{equation}
Applying the transmission factors gave sample powers of 0.052--0.520~mW (488~nm) and 0.055--0.550~mW (532~nm), corresponding to estimated power-density ranges of 0.265--2.65 and 0.280--2.80~kW~cm$^{-2}$, respectively. Each spectrum was fitted in Origin with three Gaussian components over 1.50--2.35~eV (488~nm) or 1.60--2.20~eV (532~nm). The power-law exponents were obtained from linear fits to the logarithms of the integrated intensities and power densities. Their standard errors describe the scatter around the fitted lines; systematic uncertainties in laser power and spot size were not included.

\subsection{Low-Energy PL-Tail Analysis}

The effective PL-tail energy $E_{\mathrm{tail}}$ was obtained by fitting $\ln[I_{\mathrm{PL}}(E)/E^2]$ between 1.65 and 1.70~eV, as described in the main text. The reference spectrum was not included in this comparison, which was restricted to the common low-energy emission region of the V-containing flakes. The spectra were analyzed on their supplied photon-energy axis without an additional spectral-density conversion.

The corresponding relation between emitted photon intensity and absorptance, $\mathcal{A}(E)$, in the Boltzmann limit of the generalized Planck law is\supercite{Wurfel1982}
\begin{equation}
I_{\mathrm{PL}}(E)\propto\mathcal{A}(E)E^2\exp[-E/(k_{\mathrm B}T)].
\end{equation}
Under suitable quasi-equilibrium conditions, this relation can be used to recover absorption-edge characteristics from PL.\supercite{Barugkin2015,Ledinsky2019,Witt2024} Here the emitting population temperature was not independently determined. At the nominal sample temperature (4~K), $1/(k_{\mathrm B}T)\approx2900$~eV$^{-1}$, much larger than the measured inverse PL-tail energies (approximately 14--28~eV$^{-1}$). The thermal correction was not applied; instead, the analysis compares the measured emission tails directly.\supercite{Bhattacharya2015,Wu2016}

The fitted values are $35.2\pm1.1$~meV (triangle), $73\pm12$~meV (tricorn) and $69\pm14$~meV (star). The uncertainty in $E_{\mathrm{tail}}=1/b$ was obtained by propagating the standard error of the fitted slope $b$:
\begin{equation}
\sigma_{E_{\mathrm{tail}}}=\frac{\sigma_b}{b^2}.
\end{equation}
The parameter characterizes broadening of the observed emission profile and is distinguished from an absorption-derived Urbach energy.

\section{Atomic Force Microscopy and Kelvin Probe Force Microscopy}

\subsection{Additional Acquisition Details}

All AFM and KPFM measurements were performed in ambient air at room temperature, with a relative humidity of 32--34\%. The nominal tip radius of the PFQNE-AL probes was 5~nm. The $20\times20$~$\mu$m$^2$ maps were acquired at 0.3~Hz with $512\times512$ pixels; the $60\times30$~$\mu$m$^2$ maps were acquired at 0.2~Hz with $512\times256$ pixels. 

\subsection{Surface Potential Map Referencing}

The CPD maps were independently referenced to the minimum CPD recorded in each map:
\begin{equation}
V_{\mathrm{rel}}(x,y)=V_{\mathrm{CPD}}(x,y)-\min_{x',y'}V_{\mathrm{CPD}}(x',y').
\end{equation}
This constant offset preserves all local CPD differences within each map, including intraflake variations and the CPD contrast between the flakes and the surrounding substrate. Absolute CPD levels cannot be directly compared between the independently referenced maps. The ranges of 500 and 140~mV correspond to the color scales of the two maps rather than to absolute flake--substrate CPD differences. Absolute work functions were not determined.

\clearpage
\section{First-Principles Calculations and Phonon Symmetry}

\subsection{Selection of Alloy Compositions and Dynamical Stability}

\begin{figure}[H]
\centering
\includegraphics[width=0.96\textwidth]{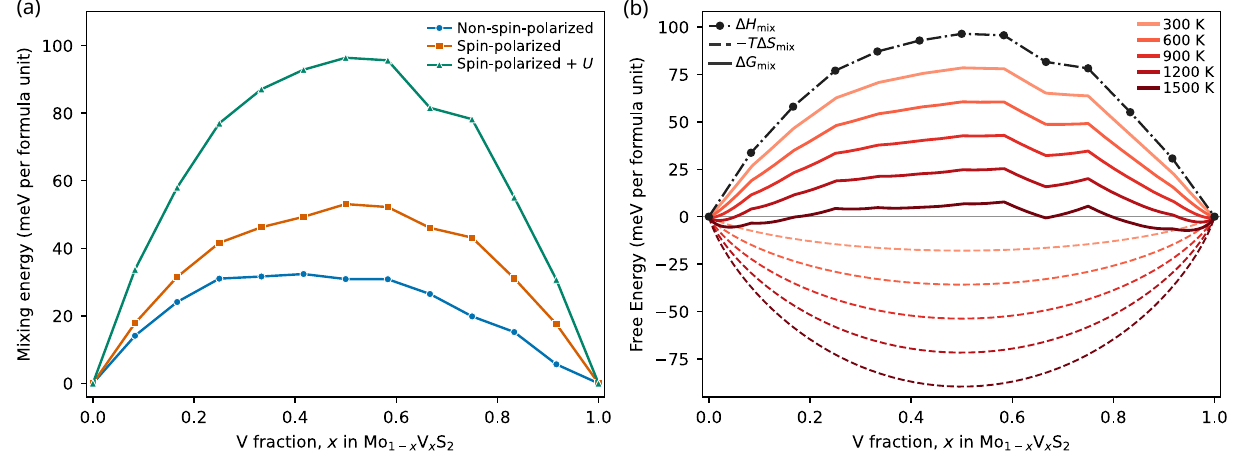}
\caption{Calculated mixing energies of monolayer \alloy{}. (a) Comparison of the three levels of theory: non-spin-polarized (ISPIN1), spin-polarized (ISPIN2) and spin-polarized DFT+$U$ (ISPIN2+U). (b) Gibbs free energy of mixing at different temperatures obtained using spin-polarized DFT+$U$.}
\label{fig:dft_mixing}
\end{figure}

The initial calculations compared the mixing energies of monolayer \alloy{} alloys using non-spin-polarized, spin-polarized and spin-polarized DFT+$U$ approaches (Figure~\ref{fig:dft_mixing}). The inclusion of spin polarization and the Hubbard correction increases the calculated mixing energy, particularly near $x=0.5$. The spin-polarized DFT+$U$ approach was adopted for the subsequent vibrational calculations. The Gibbs free energies of mixing show that finite-temperature contributions can favor mixing in the composition ranges close to the Mo-rich and V-rich limits. Based on these results, compositions $x=2/12$, $3/12$, $9/12$ and $10/12$ (rounded to 0.17, 0.25, 0.75 and 0.83) were selected for phonon calculations.

\begin{figure}[H]
\centering
\includegraphics[width=0.48\textwidth,height=0.70\textheight,keepaspectratio]{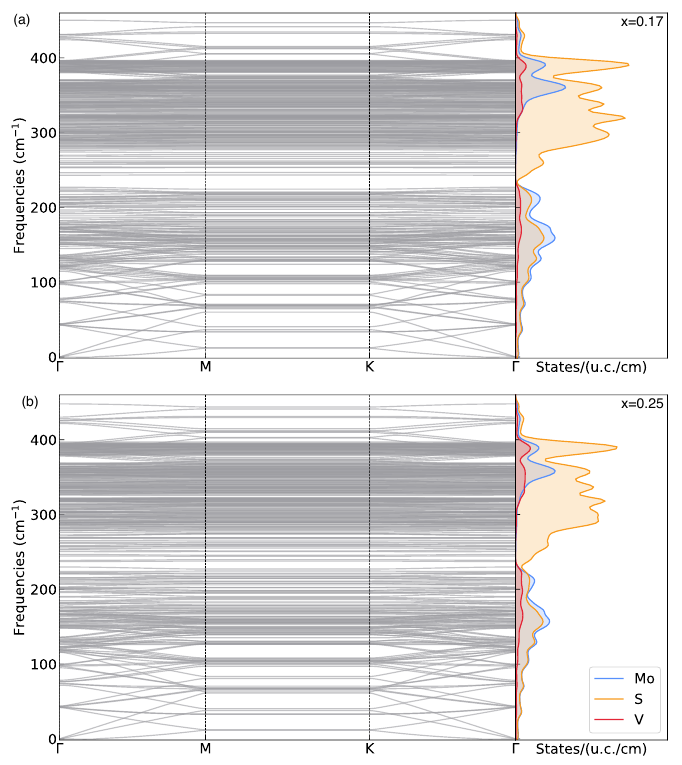}\hfill
\includegraphics[width=0.48\textwidth,height=0.70\textheight,keepaspectratio]{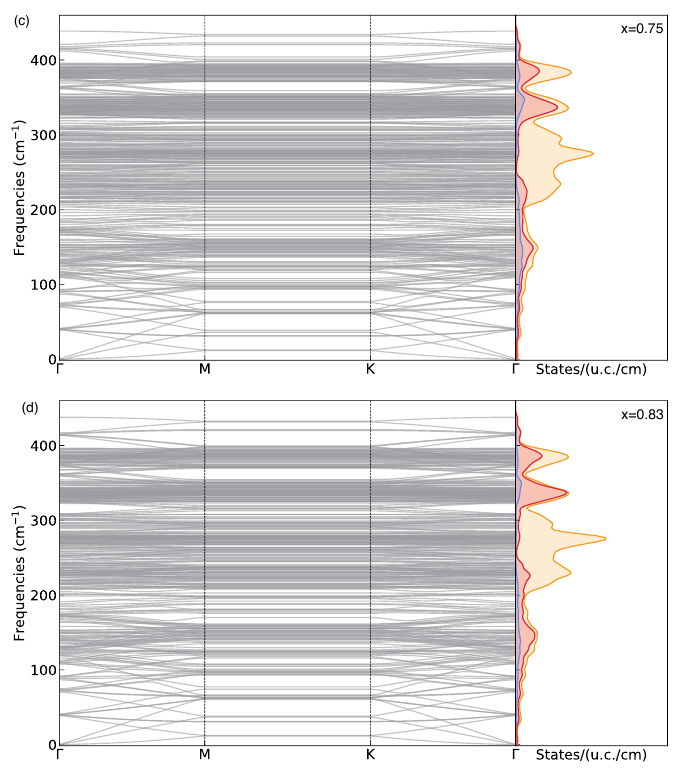}
\caption{Calculated phonon dispersions and element-projected phonon densities of states of monolayer \alloy{} with (a) $x=0.17$, (b) $x=0.25$, (c) $x=0.75$ and (d) $x=0.83$.}
\label{fig:dft_dispersion}
\end{figure}

The calculated phonon dispersions and element-projected phonon densities of states are presented in Figure~\ref{fig:dft_dispersion}. The absence of imaginary phonon frequencies supports dynamical stability of the four selected model structures. These calculations support the interpretation of compositional trends in the experimental Raman spectra. The model metal-site fractions are not assigned directly to individual EDX-derived flake populations.

\subsection{Symmetry Reduction and Raman Selection Rules}

The four calculated alloy configurations have $C_s$ point symmetry, with the mirror plane parallel to the basal plane. In this description, the phonon eigenvectors are classified according to their parity under reflection in the basal plane: $A'$ (even) and $A''$ (odd). The reduction from $D_{3h}$ symmetry of pristine monolayer \mos{} to $C_s$ correlates the $A_1'$ and both components of the degenerate $E'$ representation with $A'$. The $E''$ representation correlates with two $A''$ modes:
\begin{equation}
\begin{aligned}
A_1'&\longrightarrow A', & E'&\longrightarrow A'+A',\\
E''&\longrightarrow A''+A''.
\end{aligned}
\end{equation}
The corresponding $E'$ degeneracy is no longer symmetry-protected in the alloy. Modes derived from different parent representations can also mix when they transform according to the same $C_s$ representation.

The symmetry-allowed Raman tensors and their angular dependence in the co-rotating polarization geometry are given in the main text. The $A'$ tensor permits the in-plane polarizability components $xx$, $yy$ and $xy$, together with $zz$, whereas the $A''$ tensor permits $xz$ and $yz$ components. Although both representations are Raman-active by group theory, only $A'$ phonons are allowed in ideal basal-plane backscattering with purely in-plane incident and analyzed polarizations. The symmetry labels describe the transformation of the full phonon eigenvector and do not by themselves assign a mode to V, Mo or S motion.

\subsection{Calculated Phonon Frequencies and Symmetry Assignments}

Table~\ref{tab:dft_symmetry_modes} lists the complete set of nonzero-frequency modes and their symmetry labels reported in the first-principles vibrational study. For each modeled composition, the reported list contains 178 modes of $A'$ symmetry and 143 modes of $A''$ symmetry. Frequencies are sorted independently for each composition; entries on the same row are not a mode-by-mode correspondence. The $A'$ entries indicate symmetry-allowed candidates in the experimental geometry, not calculated Raman intensities. The phonon spectra and selection rules are used to assess trends and allowed symmetry contributions rather than to assign individual experimental Raman peaks solely from frequency proximity.

\small
\begin{longtable}{rr rr rr rr}
\caption{Calculated phonon frequencies (\wn) and $C_s$ symmetry labels for the four \alloy{} model compositions.}\label{tab:dft_symmetry_modes}\\
\toprule
\multicolumn{2}{c}{$x=0.17$} & \multicolumn{2}{c}{$x=0.25$} & \multicolumn{2}{c}{$x=0.75$} & \multicolumn{2}{c}{$x=0.83$}\\
\cmidrule(lr){1-2}\cmidrule(lr){3-4}\cmidrule(lr){5-6}\cmidrule(lr){7-8}
Frequency & Sym. & Frequency & Sym. & Frequency & Sym. & Frequency & Sym.\\
\midrule
\endfirsthead
\multicolumn{8}{l}{\tablename~\thetable{} (continued)}\\
\toprule
\multicolumn{2}{c}{$x=0.17$} & \multicolumn{2}{c}{$x=0.25$} & \multicolumn{2}{c}{$x=0.75$} & \multicolumn{2}{c}{$x=0.83$}\\
\cmidrule(lr){1-2}\cmidrule(lr){3-4}\cmidrule(lr){5-6}\cmidrule(lr){7-8}
Frequency & Sym. & Frequency & Sym. & Frequency & Sym. & Frequency & Sym.\\
\midrule
\endhead
\midrule
\multicolumn{8}{r}{Continued on the next page}\\
\endfoot
\bottomrule
\endlastfoot
42.427 & $A''$ & 41.821 & $A''$ & 39.086 & $A''$ & 38.67 & $A''$ \\
42.86 & $A''$ & 42.395 & $A''$ & 39.409 & $A''$ & 39.519 & $A''$ \\
43.289 & $A''$ & 42.462 & $A''$ & 39.936 & $A''$ & 39.82 & $A''$ \\
43.727 & $A''$ & 42.979 & $A''$ & 40.764 & $A''$ & 40.176 & $A''$ \\
43.912 & $A''$ & 43.377 & $A''$ & 40.859 & $A''$ & 40.586 & $A''$ \\
44.254 & $A''$ & 43.856 & $A''$ & 41.332 & $A''$ & 40.961 & $A''$ \\
72.823 & $A'$ & 71.713 & $A'$ & 69.567 & $A'$ & 70.225 & $A'$ \\
74.657 & $A'$ & 73.573 & $A'$ & 71.222 & $A'$ & 71.877 & $A'$ \\
74.77 & $A'$ & 74.467 & $A'$ & 71.815 & $A'$ & 72.029 & $A'$ \\
76.885 & $A'$ & 76.265 & $A'$ & 73.109 & $A'$ & 73.247 & $A'$ \\
77.49 & $A'$ & 76.802 & $A'$ & 74.373 & $A'$ & 73.49 & $A'$ \\
78.651 & $A'$ & 78.381 & $A'$ & 75.251 & $A'$ & 74.632 & $A'$ \\
96.909 & $A''$ & 95.042 & $A''$ & 86.954 & $A''$ & 86.616 & $A''$ \\
98.411 & $A''$ & 97.327 & $A''$ & 88.985 & $A''$ & 88.354 & $A''$ \\
98.953 & $A''$ & 97.569 & $A''$ & 90.518 & $A''$ & 89.227 & $A''$ \\
99.795 & $A''$ & 98.271 & $A''$ & 91.039 & $A''$ & 90.785 & $A''$ \\
101.085 & $A''$ & 99.013 & $A''$ & 91.919 & $A''$ & 91.444 & $A''$ \\
101.539 & $A''$ & 100.034 & $A''$ & 93.388 & $A''$ & 91.644 & $A''$ \\
114.63 & $A'$ & 115.778 & $A'$ & 108.741 & $A''$ & 107.941 & $A''$ \\
116.911 & $A'$ & 115.962 & $A'$ & 109.913 & $A''$ & 108.521 & $A''$ \\
118.618 & $A'$ & 117.024 & $A''$ & 110.477 & $A''$ & 109.867 & $A''$ \\
119.105 & $A''$ & 117.436 & $A'$ & 111.655 & $A''$ & 110.819 & $A''$ \\
120.466 & $A''$ & 118.714 & $A''$ & 113.231 & $A''$ & 111.493 & $A''$ \\
120.557 & $A'$ & 119.135 & $A'$ & 113.632 & $A'$ & 112.988 & $A''$ \\
120.749 & $A''$ & 119.178 & $A''$ & 113.804 & $A''$ & 116.089 & $A'$ \\
120.945 & $A'$ & 120.936 & $A''$ & 115.821 & $A'$ & 118.729 & $A'$ \\
122.375 & $A'$ & 121.483 & $A'$ & 116.895 & $A'$ & 119.438 & $A'$ \\
122.62 & $A''$ & 122.297 & $A''$ & 117.273 & $A'$ & 120.087 & $A'$ \\
123.254 & $A''$ & 123.068 & $A'$ & 120.126 & $A'$ & 121.464 & $A'$ \\
125.339 & $A''$ & 123.592 & $A''$ & 121.708 & $A'$ & 123.025 & $A'$ \\
126.442 & $A'$ & 126.159 & $A'$ & 124.097 & $A'$ & 123.387 & $A'$ \\
128.379 & $A'$ & 127.121 & $A'$ & 124.708 & $A'$ & 124.764 & $A'$ \\
129.232 & $A'$ & 129.358 & $A'$ & 125.715 & $A'$ & 126.364 & $A'$ \\
129.809 & $A'$ & 129.653 & $A'$ & 127.143 & $A'$ & 127.004 & $A'$ \\
131.565 & $A'$ & 129.974 & $A'$ & 127.965 & $A'$ & 127.704 & $A'$ \\
132.091 & $A'$ & 130.796 & $A'$ & 128.366 & $A'$ & 128.396 & $A'$ \\
132.508 & $A'$ & 131.745 & $A'$ & 129.37 & $A'$ & 128.972 & $A'$ \\
132.672 & $A'$ & 132.76 & $A'$ & 129.76 & $A'$ & 129.769 & $A'$ \\
133.662 & $A'$ & 133.758 & $A'$ & 131.052 & $A'$ & 130.126 & $A'$ \\
134.333 & $A'$ & 135.172 & $A'$ & 131.901 & $A'$ & 130.523 & $A'$ \\
135.94 & $A'$ & 135.701 & $A'$ & 132.516 & $A'$ & 131.069 & $A'$ \\
136.152 & $A'$ & 136.066 & $A'$ & 133.386 & $A'$ & 132.582 & $A'$ \\
144.891 & $A'$ & 148.127 & $A'$ & 135.139 & $A''$ & 135.29 & $A''$ \\
148.103 & $A'$ & 148.173 & $A''$ & 137.185 & $A''$ & 135.938 & $A''$ \\
150.403 & $A''$ & 149.002 & $A''$ & 138.548 & $A''$ & 137.432 & $A''$ \\
150.985 & $A'$ & 149.691 & $A'$ & 139.56 & $A''$ & 139.232 & $A''$ \\
151.093 & $A'$ & 150.564 & $A''$ & 140.235 & $A''$ & 139.512 & $A''$ \\
151.115 & $A''$ & 151.04 & $A'$ & 141.751 & $A''$ & 139.947 & $A''$ \\
153.16 & $A''$ & 151.413 & $A''$ & 143.379 & $A''$ & 140.957 & $A''$ \\
153.433 & $A''$ & 152.035 & $A''$ & 143.939 & $A''$ & 141.507 & $A''$ \\
155.467 & $A''$ & 152.668 & $A''$ & 145.302 & $A''$ & 142.964 & $A''$ \\
155.674 & $A''$ & 154.647 & $A''$ & 146.16 & $A''$ & 143.948 & $A''$ \\
156.813 & $A''$ & 156.064 & $A''$ & 147.027 & $A''$ & 145.055 & $A''$ \\
157.434 & $A''$ & 156.508 & $A''$ & 148.986 & $A'$ & 146.335 & $A''$ \\
157.642 & $A'$ & 157.612 & $A'$ & 149.265 & $A''$ & 148.924 & $A''$ \\
158.038 & $A''$ & 157.69 & $A''$ & 150.052 & $A'$ & 149.268 & $A'$ \\
159.848 & $A'$ & 159.398 & $A'$ & 151.812 & $A''$ & 150.002 & $A''$ \\
160.012 & $A''$ & 160.079 & $A''$ & 152.761 & $A'$ & 150.998 & $A'$ \\
160.539 & $A''$ & 160.863 & $A''$ & 153.514 & $A''$ & 152.868 & $A'$ \\
161.805 & $A''$ & 161.238 & $A''$ & 156.047 & $A''$ & 153.016 & $A''$ \\
163.216 & $A''$ & 163.815 & $A'$ & 158.587 & $A'$ & 158.189 & $A''$ \\
163.315 & $A'$ & 165.505 & $A'$ & 160.327 & $A''$ & 163.295 & $A''$ \\
166.542 & $A''$ & 165.583 & $A''$ & 165.77 & $A'$ & 164.717 & $A'$ \\
167.314 & $A''$ & 165.919 & $A''$ & 166.411 & $A''$ & 166.947 & $A'$ \\
167.691 & $A'$ & 166.872 & $A'$ & 167.613 & $A'$ & 168.255 & $A'$ \\
168.064 & $A'$ & 167.051 & $A'$ & 169.5 & $A'$ & 170.645 & $A'$ \\
170.218 & $A'$ & 167.804 & $A'$ & 169.594 & $A'$ & 171.321 & $A'$ \\
170.943 & $A'$ & 169.856 & $A'$ & 170.937 & $A'$ & 171.62 & $A'$ \\
171.272 & $A'$ & 170.256 & $A'$ & 171.842 & $A'$ & 172.145 & $A'$ \\
171.904 & $A'$ & 170.514 & $A'$ & 172.47 & $A'$ & 173.08 & $A'$ \\
172.375 & $A'$ & 171.235 & $A'$ & 173.073 & $A'$ & 174.319 & $A'$ \\
172.814 & $A'$ & 171.775 & $A'$ & 173.288 & $A'$ & 174.506 & $A'$ \\
173.272 & $A'$ & 172.122 & $A''$ & 174.819 & $A'$ & 174.693 & $A'$ \\
173.57 & $A''$ & 173.812 & $A'$ & 175.835 & $A'$ & 177.379 & $A'$ \\
174.883 & $A'$ & 175.102 & $A'$ & 176.791 & $A'$ & 180.631 & $A'$ \\
176.804 & $A''$ & 175.857 & $A''$ & 180.173 & $A'$ & 181.895 & $A'$ \\
177.157 & $A'$ & 177.518 & $A'$ & 182.8 & $A'$ & 184.687 & $A'$ \\
178.804 & $A'$ & 179.091 & $A'$ & 183.987 & $A'$ & 186.759 & $A'$ \\
179.498 & $A'$ & 181.191 & $A'$ & 185.666 & $A'$ & 188.514 & $A'$ \\
181.718 & $A'$ & 181.734 & $A'$ & 187.736 & $A'$ & 191.207 & $A'$ \\
182.327 & $A'$ & 182.42 & $A'$ & 191.667 & $A'$ & 198.664 & $A'$ \\
185.729 & $A'$ & 184.635 & $A'$ & 196.111 & $A'$ & 200.784 & $A'$ \\
188.61 & $A'$ & 189.6 & $A'$ & 199.889 & $A'$ & 201.868 & $A'$ \\
191.495 & $A'$ & 190.368 & $A'$ & 203.368 & $A'$ & 204.539 & $A'$ \\
193.837 & $A'$ & 195.654 & $A'$ & 205.06 & $A'$ & 207.727 & $A''$ \\
196.6 & $A'$ & 196.937 & $A'$ & 207.139 & $A'$ & 208.479 & $A''$ \\
200.361 & $A'$ & 199.57 & $A'$ & 209.148 & $A'$ & 209.614 & $A'$ \\
201.321 & $A'$ & 200.558 & $A'$ & 209.892 & $A''$ & 210.352 & $A'$ \\
201.633 & $A'$ & 200.809 & $A'$ & 210.08 & $A'$ & 211.556 & $A'$ \\
203.697 & $A'$ & 201.659 & $A'$ & 210.788 & $A''$ & 214.007 & $A''$ \\
204.449 & $A'$ & 201.98 & $A'$ & 211.825 & $A'$ & 214.264 & $A'$ \\
204.964 & $A'$ & 203.141 & $A'$ & 214.805 & $A'$ & 215.081 & $A''$ \\
206.214 & $A'$ & 206.639 & $A'$ & 215.543 & $A'$ & 215.213 & $A'$ \\
206.885 & $A'$ & 208.078 & $A'$ & 215.65 & $A''$ & 216.002 & $A''$ \\
209.482 & $A'$ & 209.636 & $A'$ & 216.375 & $A'$ & 216.433 & $A'$ \\
210.376 & $A'$ & 211 & $A'$ & 217.259 & $A''$ & 218.135 & $A''$ \\
211.068 & $A'$ & 212.608 & $A'$ & 217.271 & $A'$ & 219.209 & $A''$ \\
212.957 & $A'$ & 213.675 & $A'$ & 219.682 & $A'$ & 219.546 & $A'$ \\
213.989 & $A'$ & 215.063 & $A'$ & 220.02 & $A''$ & 220.251 & $A'$ \\
214.469 & $A'$ & 215.376 & $A'$ & 220.818 & $A''$ & 220.305 & $A''$ \\
217.377 & $A'$ & 220.441 & $A'$ & 221.232 & $A'$ & 223.04 & $A'$ \\
221.188 & $A'$ & 221.412 & $A'$ & 222.478 & $A''$ & 223.61 & $A'$ \\
222.608 & $A'$ & 222.256 & $A'$ & 223.475 & $A'$ & 224.178 & $A'$ \\
224.577 & $A'$ & 224.022 & $A'$ & 223.61 & $A''$ & 225.828 & $A'$ \\
227.021 & $A'$ & 229.839 & $A'$ & 225.095 & $A'$ & 226.022 & $A'$ \\
243.014 & $A''$ & 237.023 & $A''$ & 225.499 & $A'$ & 226.706 & $A'$ \\
246.304 & $A''$ & 238.719 & $A''$ & 227.365 & $A'$ & 227.21 & $A''$ \\
252.949 & $A''$ & 244.617 & $A''$ & 228.47 & $A'$ & 227.554 & $A''$ \\
253.979 & $A''$ & 246.669 & $A''$ & 229.469 & $A''$ & 228.312 & $A'$ \\
257.502 & $A''$ & 250.464 & $A''$ & 230.234 & $A'$ & 228.344 & $A''$ \\
259.23 & $A''$ & 252.994 & $A''$ & 230.795 & $A''$ & 229.535 & $A''$ \\
260.054 & $A''$ & 254.099 & $A''$ & 231.641 & $A''$ & 229.863 & $A'$ \\
262.159 & $A''$ & 256.628 & $A''$ & 232.478 & $A'$ & 229.947 & $A''$ \\
265.382 & $A''$ & 257.682 & $A''$ & 232.815 & $A''$ & 230.736 & $A''$ \\
268.589 & $A''$ & 258.558 & $A''$ & 233.534 & $A''$ & 231.404 & $A''$ \\
269.834 & $A''$ & 261.621 & $A''$ & 233.774 & $A''$ & 232.531 & $A''$ \\
274.032 & $A''$ & 262.804 & $A''$ & 235.089 & $A''$ & 232.666 & $A'$ \\
276.392 & $A'$ & 264.83 & $A''$ & 235.707 & $A''$ & 233.123 & $A'$ \\
278.411 & $A''$ & 268.226 & $A''$ & 237.078 & $A''$ & 233.448 & $A''$ \\
280.16 & $A''$ & 268.906 & $A''$ & 237.938 & $A''$ & 234.806 & $A''$ \\
281.231 & $A''$ & 269.2 & $A''$ & 238.018 & $A'$ & 235.678 & $A''$ \\
281.939 & $A'$ & 271.495 & $A'$ & 239.822 & $A'$ & 236.59 & $A''$ \\
282.676 & $A''$ & 272.82 & $A''$ & 240.33 & $A''$ & 236.854 & $A''$ \\
283.718 & $A''$ & 275.927 & $A''$ & 241.222 & $A''$ & 236.951 & $A''$ \\
285.494 & $A''$ & 278.388 & $A''$ & 241.622 & $A'$ & 238.908 & $A''$ \\
286.049 & $A''$ & 279.139 & $A'$ & 243.074 & $A''$ & 239.447 & $A''$ \\
286.781 & $A''$ & 280.549 & $A'$ & 244.332 & $A''$ & 240.324 & $A'$ \\
288.536 & $A''$ & 281.516 & $A''$ & 244.877 & $A''$ & 241.204 & $A''$ \\
288.843 & $A''$ & 282.207 & $A''$ & 245.603 & $A''$ & 242.507 & $A'$ \\
289.712 & $A''$ & 283.237 & $A''$ & 246.388 & $A''$ & 242.526 & $A''$ \\
289.995 & $A''$ & 284.794 & $A''$ & 247.211 & $A''$ & 242.818 & $A'$ \\
290.04 & $A'$ & 285.221 & $A''$ & 248.772 & $A''$ & 243.692 & $A''$ \\
290.393 & $A''$ & 286.578 & $A''$ & 249.678 & $A''$ & 245.67 & $A''$ \\
290.919 & $A''$ & 286.886 & $A''$ & 252.26 & $A''$ & 247.655 & $A'$ \\
291.946 & $A''$ & 287.282 & $A'$ & 253.115 & $A'$ & 248.051 & $A''$ \\
292.447 & $A''$ & 288.493 & $A''$ & 254.501 & $A'$ & 250.204 & $A''$ \\
293.077 & $A''$ & 288.72 & $A''$ & 254.645 & $A''$ & 251.429 & $A''$ \\
293.953 & $A''$ & 288.905 & $A'$ & 255.917 & $A''$ & 252.617 & $A'$ \\
294.359 & $A''$ & 289.512 & $A'$ & 257.473 & $A''$ & 252.848 & $A''$ \\
295.698 & $A''$ & 289.653 & $A''$ & 258.651 & $A''$ & 253.543 & $A''$ \\
295.976 & $A'$ & 290.134 & $A''$ & 259.214 & $A''$ & 255.128 & $A''$ \\
296.934 & $A''$ & 291.4 & $A''$ & 260.429 & $A''$ & 256.071 & $A''$ \\
298.28 & $A''$ & 291.645 & $A''$ & 262.804 & $A''$ & 257.747 & $A''$ \\
299.195 & $A''$ & 291.961 & $A''$ & 263.551 & $A''$ & 257.956 & $A''$ \\
299.464 & $A'$ & 293.464 & $A''$ & 263.792 & $A''$ & 260.269 & $A''$ \\
299.545 & $A''$ & 294.271 & $A''$ & 265.302 & $A''$ & 261.715 & $A''$ \\
300.51 & $A''$ & 295.775 & $A''$ & 265.539 & $A''$ & 262.451 & $A''$ \\
300.988 & $A''$ & 296.197 & $A''$ & 266.885 & $A''$ & 263.805 & $A''$ \\
301.801 & $A'$ & 297.549 & $A''$ & 268.519 & $A''$ & 264.534 & $A''$ \\
301.844 & $A''$ & 297.611 & $A'$ & 268.818 & $A'$ & 265.398 & $A''$ \\
302.185 & $A''$ & 297.802 & $A''$ & 269.845 & $A'$ & 266.416 & $A'$ \\
302.622 & $A''$ & 298.652 & $A''$ & 270.16 & $A''$ & 267.377 & $A''$ \\
303.907 & $A''$ & 299.419 & $A''$ & 270.659 & $A'$ & 268.529 & $A'$ \\
304.139 & $A''$ & 300.111 & $A''$ & 271.088 & $A''$ & 268.713 & $A''$ \\
305.742 & $A''$ & 301.878 & $A''$ & 271.099 & $A'$ & 269.32 & $A'$ \\
306.581 & $A''$ & 302.308 & $A''$ & 271.358 & $A'$ & 269.475 & $A''$ \\
307.02 & $A''$ & 302.328 & $A'$ & 272.826 & $A''$ & 270.224 & $A'$ \\
307.62 & $A''$ & 303.015 & $A''$ & 273.228 & $A'$ & 270.49 & $A'$ \\
308.83 & $A''$ & 303.278 & $A''$ & 273.562 & $A''$ & 270.648 & $A''$ \\
310.266 & $A''$ & 303.785 & $A'$ & 274.114 & $A'$ & 271.19 & $A'$ \\
310.517 & $A''$ & 304.029 & $A''$ & 274.414 & $A'$ & 271.404 & $A''$ \\
311.377 & $A'$ & 304.346 & $A''$ & 274.623 & $A''$ & 272.851 & $A''$ \\
311.535 & $A''$ & 306.071 & $A''$ & 275.248 & $A''$ & 272.864 & $A'$ \\
312.095 & $A''$ & 306.673 & $A''$ & 275.687 & $A''$ & 273.754 & $A'$ \\
313.804 & $A''$ & 307.463 & $A''$ & 276.124 & $A'$ & 274.287 & $A'$ \\
315.027 & $A''$ & 308.231 & $A''$ & 276.64 & $A''$ & 275.119 & $A'$ \\
315.648 & $A''$ & 308.892 & $A''$ & 277.421 & $A''$ & 275.306 & $A''$ \\
316.514 & $A''$ & 310.237 & $A''$ & 277.799 & $A''$ & 275.7 & $A''$ \\
317.175 & $A''$ & 310.435 & $A''$ & 277.807 & $A'$ & 275.925 & $A''$ \\
318.144 & $A''$ & 312.484 & $A''$ & 278.164 & $A'$ & 276.158 & $A''$ \\
319.086 & $A''$ & 312.747 & $A'$ & 278.414 & $A''$ & 276.312 & $A'$ \\
319.377 & $A''$ & 313.629 & $A''$ & 280.235 & $A'$ & 277.031 & $A''$ \\
319.957 & $A''$ & 314.041 & $A''$ & 280.532 & $A''$ & 277.441 & $A'$ \\
320.09 & $A''$ & 315.261 & $A''$ & 280.911 & $A'$ & 277.648 & $A''$ \\
320.246 & $A''$ & 316.964 & $A''$ & 281.481 & $A'$ & 277.994 & $A''$ \\
320.379 & $A''$ & 317.235 & $A''$ & 282.497 & $A'$ & 278.207 & $A''$ \\
321.009 & $A''$ & 317.754 & $A'$ & 283.908 & $A'$ & 278.686 & $A''$ \\
321.134 & $A''$ & 318.032 & $A''$ & 284.727 & $A'$ & 278.75 & $A''$ \\
321.486 & $A''$ & 318.414 & $A''$ & 285.6 & $A''$ & 278.904 & $A'$ \\
321.724 & $A'$ & 318.505 & $A''$ & 286.704 & $A''$ & 279.851 & $A''$ \\
321.733 & $A''$ & 318.982 & $A''$ & 287.748 & $A'$ & 280.286 & $A'$ \\
321.953 & $A''$ & 319.62 & $A''$ & 288.017 & $A''$ & 280.644 & $A'$ \\
322.426 & $A''$ & 319.65 & $A'$ & 290.174 & $A'$ & 281.8 & $A'$ \\
322.891 & $A''$ & 319.981 & $A''$ & 292.317 & $A''$ & 282.149 & $A'$ \\
323.567 & $A''$ & 320.463 & $A''$ & 292.772 & $A''$ & 283.386 & $A'$ \\
324.119 & $A'$ & 320.696 & $A''$ & 293.941 & $A''$ & 284.227 & $A'$ \\
324.68 & $A'$ & 321.164 & $A''$ & 294.292 & $A''$ & 285.17 & $A'$ \\
327.039 & $A'$ & 321.478 & $A'$ & 294.784 & $A''$ & 285.339 & $A'$ \\
327.897 & $A'$ & 321.539 & $A''$ & 296.448 & $A'$ & 288.864 & $A''$ \\
328.582 & $A'$ & 322.104 & $A''$ & 297.312 & $A''$ & 290.715 & $A''$ \\
329.521 & $A'$ & 325.98 & $A'$ & 298.665 & $A''$ & 291.421 & $A''$ \\
330.454 & $A'$ & 326.629 & $A'$ & 298.854 & $A''$ & 292.832 & $A''$ \\
331.513 & $A'$ & 327.446 & $A'$ & 299.343 & $A'$ & 293.679 & $A'$ \\
332.541 & $A'$ & 327.88 & $A'$ & 300.131 & $A''$ & 295.298 & $A''$ \\
333.317 & $A'$ & 329.219 & $A'$ & 301.55 & $A''$ & 296.378 & $A''$ \\
333.691 & $A'$ & 329.689 & $A'$ & 302.273 & $A'$ & 297.118 & $A''$ \\
334.316 & $A'$ & 330.333 & $A'$ & 302.829 & $A''$ & 300.137 & $A''$ \\
334.838 & $A'$ & 331.072 & $A'$ & 304.004 & $A'$ & 300.322 & $A'$ \\
335.511 & $A'$ & 331.638 & $A'$ & 306.761 & $A''$ & 301.103 & $A''$ \\
335.67 & $A'$ & 332.177 & $A'$ & 307.711 & $A''$ & 302.436 & $A''$ \\
336.242 & $A'$ & 332.555 & $A'$ & 307.984 & $A'$ & 302.671 & $A'$ \\
336.856 & $A'$ & 332.871 & $A'$ & 308.016 & $A''$ & 304.976 & $A''$ \\
337.01 & $A'$ & 334.443 & $A'$ & 310.214 & $A''$ & 305.819 & $A'$ \\
337.988 & $A'$ & 335.09 & $A'$ & 310.544 & $A''$ & 306.883 & $A''$ \\
338.804 & $A'$ & 335.31 & $A'$ & 312.449 & $A''$ & 307.264 & $A'$ \\
339.351 & $A'$ & 336.091 & $A'$ & 315.518 & $A'$ & 307.88 & $A''$ \\
339.78 & $A'$ & 336.449 & $A'$ & 318.803 & $A'$ & 308.077 & $A'$ \\
340.089 & $A'$ & 336.828 & $A'$ & 322.392 & $A'$ & 308.772 & $A''$ \\
340.6 & $A'$ & 337.051 & $A'$ & 322.856 & $A'$ & 322.333 & $A'$ \\
340.918 & $A'$ & 337.872 & $A'$ & 323.677 & $A'$ & 323.884 & $A''$ \\
341.337 & $A'$ & 338.234 & $A'$ & 326.388 & $A'$ & 324.087 & $A'$ \\
341.7 & $A'$ & 338.723 & $A'$ & 326.77 & $A'$ & 325.424 & $A'$ \\
342.188 & $A'$ & 339.432 & $A'$ & 327.299 & $A'$ & 325.473 & $A''$ \\
343.459 & $A'$ & 340.107 & $A'$ & 327.565 & $A''$ & 325.523 & $A'$ \\
344.326 & $A'$ & 340.687 & $A'$ & 328.45 & $A''$ & 326.049 & $A''$ \\
345.681 & $A'$ & 341.424 & $A'$ & 328.473 & $A'$ & 326.504 & $A''$ \\
346.811 & $A''$ & 342.391 & $A''$ & 329.004 & $A'$ & 326.685 & $A'$ \\
347.323 & $A'$ & 342.555 & $A'$ & 329.079 & $A''$ & 327.985 & $A''$ \\
348.06 & $A''$ & 342.682 & $A''$ & 329.59 & $A''$ & 328.243 & $A''$ \\
349.048 & $A'$ & 344.031 & $A'$ & 329.975 & $A''$ & 328.291 & $A'$ \\
349.538 & $A'$ & 345.413 & $A'$ & 330.123 & $A'$ & 328.843 & $A'$ \\
350.097 & $A'$ & 345.744 & $A'$ & 330.538 & $A'$ & 329.88 & $A'$ \\
351.28 & $A'$ & 347.074 & $A'$ & 330.544 & $A''$ & 330.263 & $A''$ \\
352.05 & $A'$ & 347.782 & $A'$ & 331.191 & $A'$ & 330.503 & $A''$ \\
352.574 & $A'$ & 349.009 & $A'$ & 332.267 & $A'$ & 330.649 & $A'$ \\
352.93 & $A'$ & 349.539 & $A'$ & 332.788 & $A'$ & 331.532 & $A''$ \\
353.102 & $A'$ & 350.21 & $A'$ & 333.238 & $A'$ & 331.779 & $A'$ \\
354.187 & $A'$ & 350.57 & $A'$ & 333.779 & $A'$ & 331.949 & $A''$ \\
354.673 & $A'$ & 351.51 & $A'$ & 334.041 & $A''$ & 332.569 & $A'$ \\
355.241 & $A'$ & 351.599 & $A'$ & 334.505 & $A'$ & 332.735 & $A'$ \\
355.649 & $A'$ & 352.428 & $A'$ & 334.738 & $A'$ & 333.375 & $A'$ \\
356.042 & $A'$ & 352.874 & $A'$ & 335.517 & $A'$ & 333.775 & $A'$ \\
356.544 & $A'$ & 353.128 & $A'$ & 335.822 & $A''$ & 333.958 & $A'$ \\
357.057 & $A'$ & 353.336 & $A'$ & 336.238 & $A'$ & 334.585 & $A'$ \\
357.618 & $A'$ & 353.814 & $A''$ & 336.747 & $A'$ & 334.884 & $A'$ \\
358.183 & $A'$ & 353.934 & $A''$ & 336.883 & $A'$ & 335.432 & $A'$ \\
358.565 & $A''$ & 354.352 & $A'$ & 336.902 & $A''$ & 335.833 & $A''$ \\
358.946 & $A'$ & 355.445 & $A'$ & 337.485 & $A'$ & 335.961 & $A'$ \\
359.38 & $A'$ & 355.543 & $A''$ & 338.08 & $A'$ & 336.344 & $A'$ \\
359.478 & $A''$ & 355.992 & $A'$ & 338.401 & $A'$ & 336.925 & $A''$ \\
359.792 & $A'$ & 356.297 & $A''$ & 338.457 & $A''$ & 337.309 & $A'$ \\
359.944 & $A'$ & 356.414 & $A'$ & 338.859 & $A'$ & 337.41 & $A'$ \\
360.423 & $A'$ & 356.86 & $A'$ & 339.24 & $A''$ & 337.846 & $A'$ \\
360.767 & $A''$ & 357.48 & $A'$ & 339.524 & $A'$ & 338.036 & $A'$ \\
361.064 & $A'$ & 358.066 & $A''$ & 339.737 & $A'$ & 338.097 & $A''$ \\
361.265 & $A''$ & 358.089 & $A'$ & 340.402 & $A''$ & 338.637 & $A'$ \\
361.948 & $A''$ & 358.63 & $A''$ & 340.71 & $A'$ & 339.026 & $A'$ \\
362.716 & $A'$ & 358.708 & $A'$ & 342.062 & $A'$ & 339.276 & $A'$ \\
362.854 & $A''$ & 359.77 & $A''$ & 342.196 & $A'$ & 339.974 & $A'$ \\
363.283 & $A'$ & 360.197 & $A'$ & 343.156 & $A'$ & 340.513 & $A'$ \\
363.736 & $A'$ & 360.907 & $A'$ & 343.851 & $A'$ & 340.84 & $A'$ \\
363.995 & $A''$ & 361.213 & $A'$ & 344.021 & $A'$ & 341.557 & $A'$ \\
364.393 & $A''$ & 361.352 & $A''$ & 344.082 & $A''$ & 341.959 & $A''$ \\
364.602 & $A'$ & 361.578 & $A'$ & 344.846 & $A'$ & 342.174 & $A''$ \\
365.083 & $A''$ & 361.673 & $A''$ & 345.713 & $A'$ & 342.7 & $A'$ \\
365.113 & $A'$ & 362.927 & $A''$ & 346.116 & $A''$ & 343.482 & $A'$ \\
365.569 & $A''$ & 363.494 & $A'$ & 346.802 & $A'$ & 343.503 & $A'$ \\
365.947 & $A'$ & 363.779 & $A'$ & 347.336 & $A'$ & 346.058 & $A'$ \\
366.249 & $A'$ & 363.882 & $A''$ & 347.877 & $A''$ & 347.002 & $A'$ \\
366.824 & $A''$ & 364.42 & $A''$ & 348.083 & $A'$ & 347.086 & $A'$ \\
366.902 & $A''$ & 364.509 & $A'$ & 349.773 & $A'$ & 348.989 & $A'$ \\
369.243 & $A''$ & 366.627 & $A''$ & 350.081 & $A'$ & 349.075 & $A'$ \\
369.353 & $A'$ & 366.916 & $A'$ & 350.422 & $A'$ & 350.692 & $A'$ \\
369.628 & $A'$ & 368.128 & $A'$ & 351.404 & $A'$ & 351.44 & $A'$ \\
370.036 & $A''$ & 368.237 & $A''$ & 353.506 & $A'$ & 352.132 & $A'$ \\
370.821 & $A''$ & 368.837 & $A''$ & 354.678 & $A'$ & 354.004 & $A'$ \\
380.108 & $A'$ & 378.129 & $A''$ & 361.343 & $A''$ & 359.173 & $A''$ \\
380.687 & $A'$ & 378.79 & $A'$ & 362.403 & $A''$ & 359.398 & $A''$ \\
381.743 & $A'$ & 379.778 & $A''$ & 362.958 & $A''$ & 360.095 & $A''$ \\
381.95 & $A''$ & 380.037 & $A'$ & 363.324 & $A''$ & 361.447 & $A''$ \\
382.068 & $A'$ & 380.36 & $A''$ & 364.119 & $A''$ & 361.918 & $A''$ \\
382.16 & $A'$ & 380.544 & $A'$ & 365.27 & $A''$ & 362.356 & $A''$ \\
382.501 & $A''$ & 380.72 & $A'$ & 369.1 & $A'$ & 367.263 & $A'$ \\
383.147 & $A'$ & 380.751 & $A''$ & 370.777 & $A'$ & 368.032 & $A'$ \\
383.221 & $A''$ & 381.86 & $A'$ & 372.493 & $A'$ & 370.992 & $A'$ \\
383.611 & $A'$ & 382.074 & $A''$ & 374.618 & $A''$ & 372.731 & $A''$ \\
383.784 & $A''$ & 382.804 & $A'$ & 375.311 & $A''$ & 373.68 & $A'$ \\
383.884 & $A''$ & 382.88 & $A''$ & 375.817 & $A'$ & 373.713 & $A''$ \\
384.559 & $A'$ & 383.208 & $A'$ & 376.28 & $A''$ & 373.961 & $A''$ \\
385.113 & $A''$ & 383.435 & $A'$ & 376.488 & $A'$ & 374.235 & $A''$ \\
385.374 & $A'$ & 384.622 & $A'$ & 376.801 & $A''$ & 375.644 & $A''$ \\
386.094 & $A'$ & 384.887 & $A'$ & 376.856 & $A'$ & 376.252 & $A''$ \\
386.708 & $A'$ & 385.075 & $A'$ & 377.598 & $A'$ & 376.792 & $A'$ \\
386.803 & $A'$ & 385.957 & $A'$ & 378.076 & $A'$ & 377.607 & $A'$ \\
387.734 & $A'$ & 386.507 & $A'$ & 378.434 & $A''$ & 377.982 & $A'$ \\
388.295 & $A'$ & 386.648 & $A'$ & 379.059 & $A'$ & 378.859 & $A'$ \\
388.419 & $A'$ & 387.114 & $A'$ & 379.348 & $A'$ & 379.064 & $A'$ \\
388.521 & $A'$ & 387.748 & $A'$ & 380.205 & $A'$ & 380.391 & $A'$ \\
388.943 & $A'$ & 388.248 & $A'$ & 381.055 & $A'$ & 381.705 & $A'$ \\
389.544 & $A'$ & 388.654 & $A'$ & 381.207 & $A''$ & 381.921 & $A'$ \\
389.594 & $A'$ & 389.097 & $A'$ & 381.492 & $A'$ & 382.218 & $A'$ \\
390.675 & $A'$ & 389.386 & $A'$ & 382.103 & $A'$ & 382.474 & $A'$ \\
391.332 & $A'$ & 389.865 & $A'$ & 382.673 & $A'$ & 382.648 & $A'$ \\
391.682 & $A'$ & 389.866 & $A''$ & 382.754 & $A'$ & 383.14 & $A'$ \\
392.032 & $A'$ & 390.187 & $A'$ & 383.224 & $A'$ & 383.982 & $A'$ \\
392.664 & $A'$ & 390.246 & $A''$ & 383.865 & $A'$ & 384.362 & $A'$ \\
392.694 & $A''$ & 390.68 & $A''$ & 384.009 & $A'$ & 385.269 & $A'$ \\
392.949 & $A''$ & 391.229 & $A'$ & 385.042 & $A'$ & 385.434 & $A'$ \\
392.986 & $A'$ & 391.346 & $A'$ & 385.449 & $A'$ & 385.548 & $A'$ \\
393.47 & $A'$ & 391.765 & $A''$ & 385.981 & $A'$ & 385.92 & $A'$ \\
393.653 & $A''$ & 392.056 & $A'$ & 386.183 & $A'$ & 386.507 & $A'$ \\
393.853 & $A'$ & 392.229 & $A'$ & 386.733 & $A'$ & 386.89 & $A'$ \\
393.906 & $A'$ & 392.81 & $A'$ & 387.441 & $A'$ & 387.046 & $A'$ \\
394.436 & $A'$ & 393.242 & $A'$ & 388.134 & $A'$ & 388.052 & $A'$ \\
394.442 & $A''$ & 393.486 & $A''$ & 388.712 & $A'$ & 388.699 & $A'$ \\
394.687 & $A'$ & 393.71 & $A'$ & 389.535 & $A'$ & 390.013 & $A'$ \\
394.774 & $A''$ & 393.955 & $A'$ & 389.957 & $A'$ & 390.68 & $A'$ \\
394.991 & $A'$ & 394.262 & $A'$ & 390.254 & $A'$ & 390.844 & $A'$ \\
395.243 & $A'$ & 394.485 & $A''$ & 390.748 & $A'$ & 391.82 & $A'$ \\
395.466 & $A'$ & 394.533 & $A'$ & 391.811 & $A'$ & 392.705 & $A'$ \\
395.736 & $A'$ & 394.897 & $A'$ & 393.567 & $A'$ & 394.203 & $A'$ \\
396.029 & $A'$ & 395.391 & $A'$ & 393.641 & $A'$ & 394.745 & $A'$ \\
396.112 & $A''$ & 395.855 & $A'$ & 394.706 & $A'$ & 395.789 & $A'$ \\
396.389 & $A'$ & 397.07 & $A'$ & 395.685 & $A'$ & 396.351 & $A'$ \\
424.095 & $A''$ & 421.728 & $A''$ & 412.113 & $A''$ & 413.511 & $A''$ \\
425.981 & $A''$ & 423.123 & $A''$ & 413.952 & $A''$ & 413.682 & $A''$ \\
427.477 & $A''$ & 425.342 & $A''$ & 415.259 & $A''$ & 414.343 & $A''$ \\
428.779 & $A''$ & 426.187 & $A''$ & 416.027 & $A''$ & 414.883 & $A''$ \\
430.779 & $A''$ & 428.237 & $A''$ & 417.905 & $A''$ & 415.506 & $A''$ \\
431.334 & $A''$ & 430.261 & $A''$ & 421.005 & $A''$ & 416.981 & $A''$ \\
450.309 & $A''$ & 447.947 & $A''$ & 438.735 & $A''$ & 437.847 & $A''$ \\
\end{longtable}
\normalsize

\section{Angular Dependence of Raman Intensities for $C_s$ Symmetry}
\label{sec:Cs_raman}

For the calculated Mo--V--S alloy structures belonging to the $C_s$ point group, with the mirror plane parallel to the basal plane, the Raman tensor corresponding to the $A'$ irreducible representation is given by

\begin{equation}
R(A') =
\begin{pmatrix}
a & d & 0 \\
d & b & 0 \\
0 & 0 & c
\end{pmatrix}.
\end{equation}

Considering backscattering geometry from the basal plane, the polarization vectors of the incident and scattered light in parallel and crossed configurations are defined as

\begin{equation}
\mathbf{e}_i =
\begin{pmatrix}
\cos\theta \\
\sin\theta \\
0
\end{pmatrix},
\quad
\mathbf{e}_{s,\parallel} =
\begin{pmatrix}
\cos\theta \\
\sin\theta \\
0
\end{pmatrix},
\quad
\mathbf{e}_{s,\perp} =
\begin{pmatrix}
-\sin\theta \\
\cos\theta \\
0
\end{pmatrix}.
\end{equation}

Using the Raman intensity expression
$I \propto |\mathbf{e}_s^{T}R\mathbf{e}_i|^2$,
the angular dependence of the Raman intensities in parallel and crossed polarization configurations can be expressed as

\begin{equation}
I_{\parallel}(\theta) \propto
\left|
a\cos^2\theta+b\sin^2\theta+d\sin 2\theta
\right|^2,
\end{equation}

\begin{equation}
I_{\perp}(\theta) \propto
\left|
\frac{b-a}{2}\sin 2\theta+d\cos 2\theta
\right|^2.
\end{equation}

Introducing the isotropic contribution $A=(a+b)/2$ and the anisotropic contributions $B=(a-b)/2$ and $d$, the Raman intensities can be rewritten as

\begin{equation}
I_{\parallel}(\theta) \propto
\left|A+B\cos 2\theta+d\sin 2\theta\right|^2,
\end{equation}

\begin{equation}
I_{\perp}(\theta) \propto
\left|-B\sin 2\theta+d\cos 2\theta\right|^2.
\end{equation}

Expanding these expressions allows us to identify the individual contributions to the angular dependence of the Raman intensities:

\begin{align}
I_{\parallel}(\theta) \propto {}&
|A|^2+\frac{|B|^2+|d|^2}{2}
\nonumber\\
&+2\mathrm{Re}(A^*B)\cos 2\theta
\nonumber\\
&+2\mathrm{Re}(A^*d)\sin 2\theta
\nonumber\\
&+\frac{|B|^2-|d|^2}{2}\cos 4\theta
\nonumber\\
&+\mathrm{Re}(B^*d)\sin 4\theta,
\end{align}

\begin{align}
I_{\perp}(\theta) \propto {}&
\frac{|B|^2+|d|^2}{2}
\nonumber\\
&-\frac{|B|^2-|d|^2}{2}\cos 4\theta
\nonumber\\
&-\mathrm{Re}(B^*d)\sin 4\theta.
\end{align}

In parallel polarization, the interference between the isotropic and anisotropic contributions introduces terms containing $\cos 2\theta$ and $\sin 2\theta$, giving rise to a $180^\circ$ periodicity. In crossed polarization, the isotropic contribution vanishes, leaving only terms containing $\cos 4\theta$ and $\sin 4\theta$, corresponding to a $90^\circ$ periodicity.

\begin{figure}[!htbp]
    \centering
    \includegraphics[width=\linewidth]{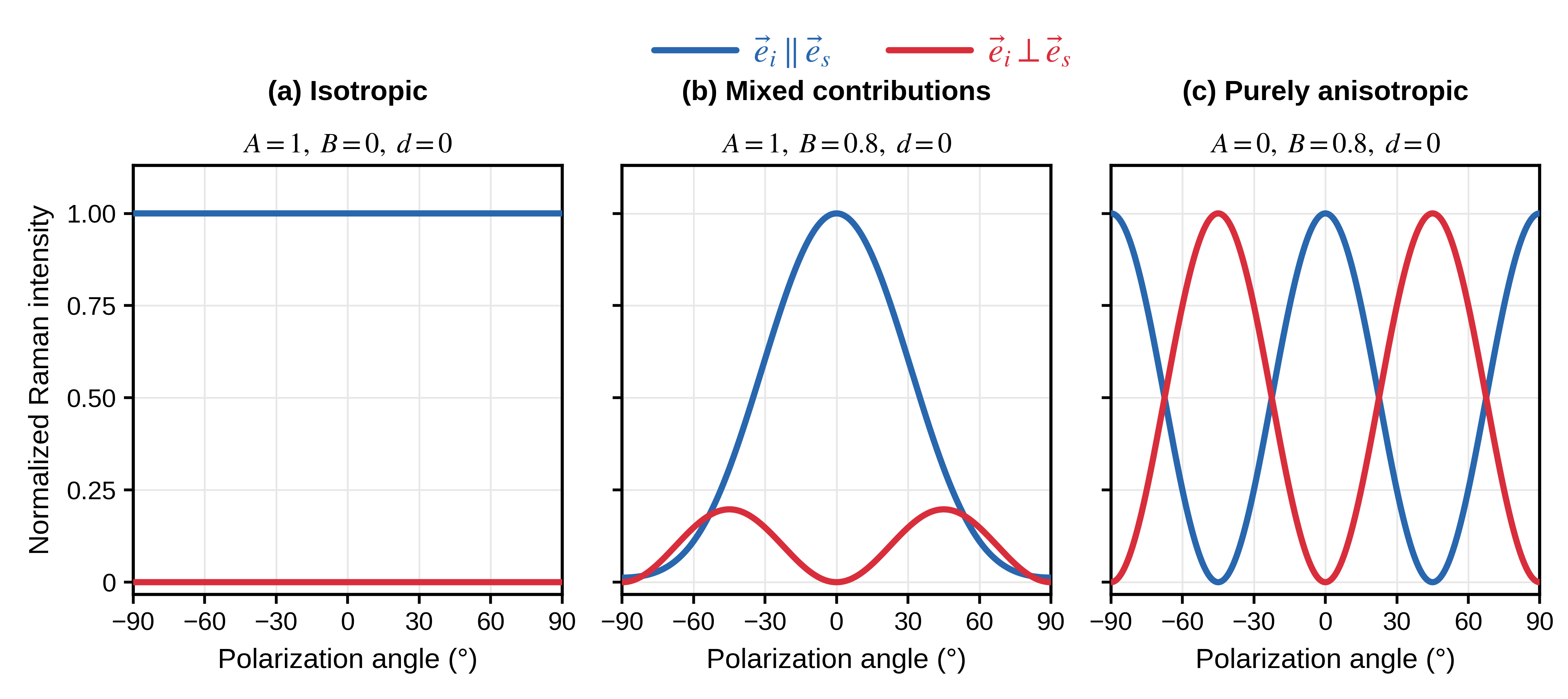}
    \caption{Calculated angular dependence of Raman intensities for
    representative $A'$ Raman tensors of $C_s$ symmetry, considering
    (a) isotropic, (b) mixed isotropic and anisotropic, and
    (c) purely anisotropic contributions.
    The Raman intensities in parallel and crossed polarization
    configurations are calculated using the indicated tensor parameters
    and normalized to the maximum intensity in each panel.}
    \label{fig:Cs_raman_calculated}
\end{figure}

Figure~\ref{fig:Cs_raman_calculated} illustrates the influence of the relative isotropic and anisotropic contributions to the Raman tensor. For an isotropic in-plane Raman tensor ($B=d=0$), the Raman intensity is independent of polarization angle in the parallel configuration and vanishes in the crossed configuration. When both isotropic and anisotropic contributions are present, a $180^\circ$ periodicity emerges in parallel polarization, while a $90^\circ$ periodicity is retained in crossed polarization. In the absence of an isotropic contribution ($A=0$), both polarization configurations exhibit a $90^\circ$ periodicity for the selected tensor parameters.

These calculations demonstrate that the reduction of crystal symmetry to $C_s$ can account for the emergence of a $180^\circ$ periodicity in parallel polarization. However, the $180^\circ$ periodicity observed experimentally in crossed polarization for the star-shaped flake cannot be reproduced using a conventional, fixed symmetric Raman tensor, indicating additional contributions to the measured anisotropic Raman response.
\clearpage

\section{Electrical Characterization}
\label{sec:electrical_si}

\subsection{Device geometry and measurement configuration}

Electrical measurements were performed on representative tricorn (G41) and star-shaped (H43) V-containing \mos{} flakes using the multi-electrode devices shown in the main manuscript. Contacts 1--8 in the tricorn and 7--8 in the star were selected for comparison because the electrode separation is approximately the same in both devices. The remaining electrodes were electrically floating during the measurements. The Si substrate, separated from the flakes by a 285~nm SiO$_2$ layer, served as the back gate.

\subsection{Low-bias current--voltage characteristics}

\begin{figure}[!htbp]
    \centering
    \includegraphics[width=\textwidth,height=0.83\textheight,keepaspectratio]{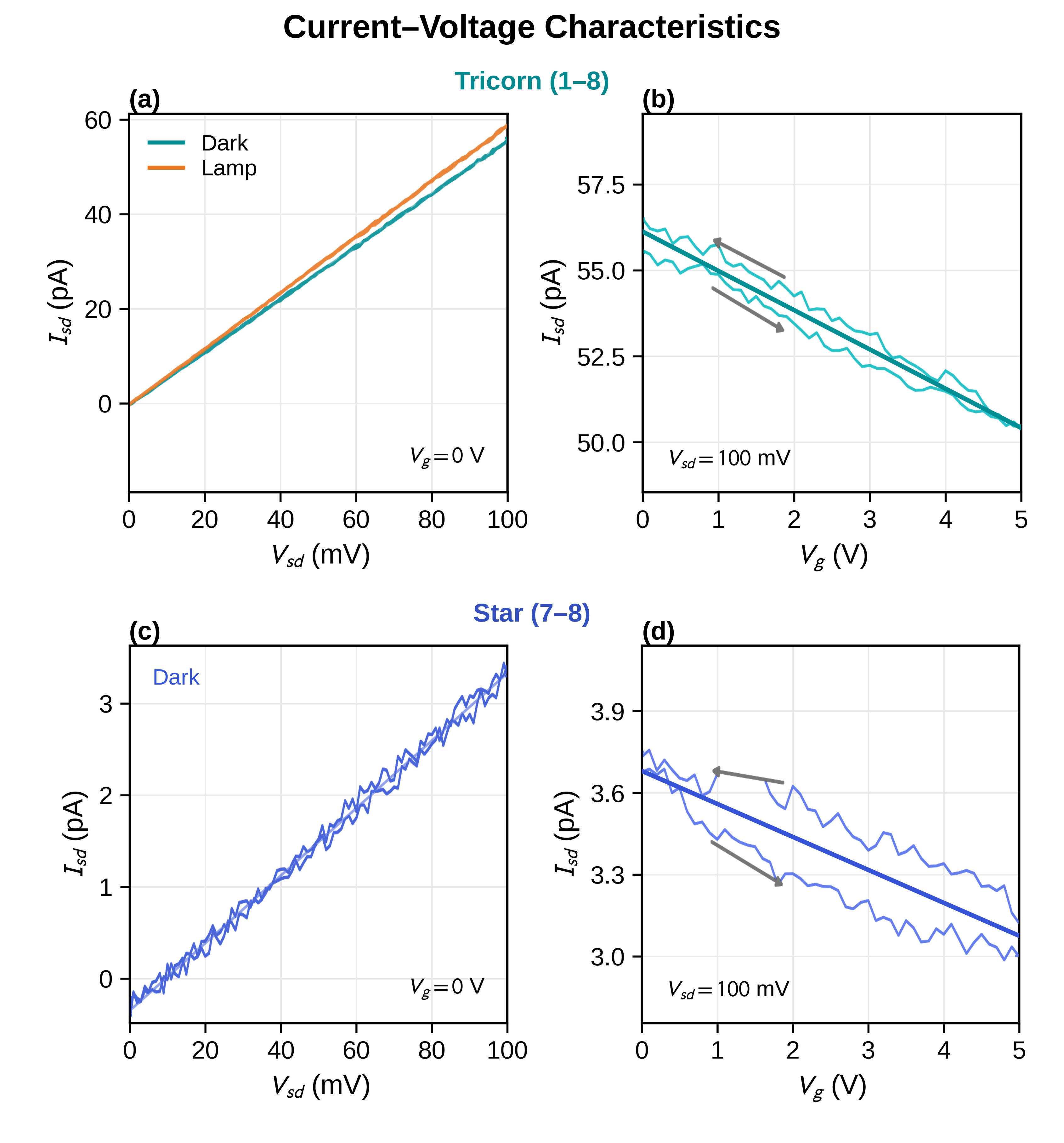}
    \caption{Output and transfer characteristics of the (a,b) tricorn
    (G41, contacts 1--8) and (c,d) star (H43, contacts 7--8).
    Output characteristics (a,c) were measured at $V_g=0$~V; dark
    and lamp-illuminated measurements are distinguished where available.
    Transfer characteristics (b,d) were measured at
    $V_{\mathrm{sd}}=100$~mV. Arrows indicate the forward and backward
    gate-voltage sweeps, and darker solid lines indicate the reported
    linear fits. Traces were digitized from the original measurement plots.}
    \label{fig:si_selected_IV}
\end{figure}

The dark current--voltage characteristics were acquired at $V_g=0$~V over a source--drain voltage range of 0--100~mV (Figure~\ref{fig:si_selected_IV}a,c) and analyzed using the linear relation
\begin{equation}
    I_{\mathrm{sd}}=I_{\mathrm{off}}+G_{\mathrm{2t}}V_{\mathrm{sd}},
    \label{eq:si_electrical_conductance}
\end{equation}
where $I_{\mathrm{off}}$ is the fitted current offset and $G_{\mathrm{2t}}$ is the two-terminal conductance. The corresponding resistance is $R_{\mathrm{2t}}=1/G_{\mathrm{2t}}$. A finite intercept was allowed to account for the current offset. The fitted parameters are summarized in Table~\ref{tab:si_electrical}; the uncertainties correspond to the reported uncertainties of the fitted slopes.

The tricorn and star exhibit conductances of $0.55753\pm0.00035$ and $0.03684\pm0.00021$~nS, respectively, corresponding to resistances of 1.79 and 27.14~G$\Omega$. Thus, the conductance of the star is approximately 15 times lower than that of the tricorn. Although the selected electrode separations are comparable, the measured conductance also depends on the effective current-path geometry and the metal--flake contact resistances. The extracted values therefore represent two-terminal device conductances rather than intrinsic material conductivities. For the tricorn, illumination with a lamp increases the conductance by approximately 5.8\% (Figure~\ref{fig:si_selected_IV}a). Since the incident optical power and spectral distribution are not specified, this observation is considered a qualitative photoresponse.

\subsection{Gate-dependent electrical response}

The transfer characteristics were acquired at a fixed source--drain voltage of $V_{\mathrm{sd}}=100$~mV by sweeping the back-gate voltage from 0 to 5~V and back to 0~V (Figure~\ref{fig:si_selected_IV}b,d). The gate-dependent current was described using the linear relation
\begin{equation}
    I_{\mathrm{sd}}(V_g)=a+g_mV_g,
    \label{eq:si_electrical_transfer}
\end{equation}
where $a$ is the fitted current at zero gate voltage and $g_m$ is the fitted slope of the transfer characteristic. To compare the relative gate response of the two devices, the fitted currents were normalized by their respective intercepts,
\begin{equation}
    \frac{I_{\mathrm{sd}}(V_g)}{I_{\mathrm{sd}}(0)}
    =1+\frac{g_m}{a}V_g.
    \label{eq:si_electrical_normalized}
\end{equation}
The relative current suppression over the investigated gate-voltage interval is given by
\begin{equation}
    \Delta I_{\mathrm{rel}}=-\frac{g_m\Delta V_g}{a}\times100\%,
    \qquad \Delta V_g=5~\mathrm{V}.
    \label{eq:si_electrical_modulation}
\end{equation}

Both devices exhibit negative fitted slopes. The relative current suppression is 10.2\% for the tricorn and 16.4\% for the star (Table~\ref{tab:si_electrical}), despite the substantially lower absolute current in the latter. The normalized fits presented in the main manuscript were calculated directly from the fitted slopes and intercepts for these same contact pairs. The observed negative gate response is consistent with acceptor-like behavior in V-containing \mos{}.\cite{Zheng2023} However, the observed modulation alone does not establish the majority-carrier polarity.

\begin{table}[!htbp]
\centering
\small
\caption{Electrical parameters obtained from the linear fits for the selected contact pairs. The conductance uncertainties represent the reported slope uncertainties. $G_{\mathrm{2t}}$ and $R_{\mathrm{2t}}$ refer to the dark output characteristics at $V_g=0$~V; $a$ and $g_m$ refer to the transfer characteristics at $V_{\mathrm{sd}}=100$~mV. The relative gate-induced current suppression is calculated using Eq.~\eqref{eq:si_electrical_modulation}.}
\label{tab:si_electrical}
\begin{tabular}{llrrrrr}
\toprule
Device & Contacts & $G_{\mathrm{2t}}$ & $R_{\mathrm{2t}}$
& $a$ & $g_m$ & $\Delta I_{\mathrm{rel}}$ \\
 & & (nS) & (G$\Omega$) & (pA) & (pA/V) & (\%) \\
\midrule
G41 & 1--8 & $0.55753\pm0.00035$ & 1.79 & 56.124 & -1.14170 & 10.2 \\
H43 & 7--8 & $0.03684\pm0.00021$ & 27.14 & 3.680 & -0.12093 & 16.4 \\
\bottomrule
\end{tabular}
\end{table}

\subsection{Gate-current transients and sweep hysteresis}

\begin{figure}[!htbp]
    \centering
    \includegraphics[width=\textwidth,height=0.83\textheight,keepaspectratio]{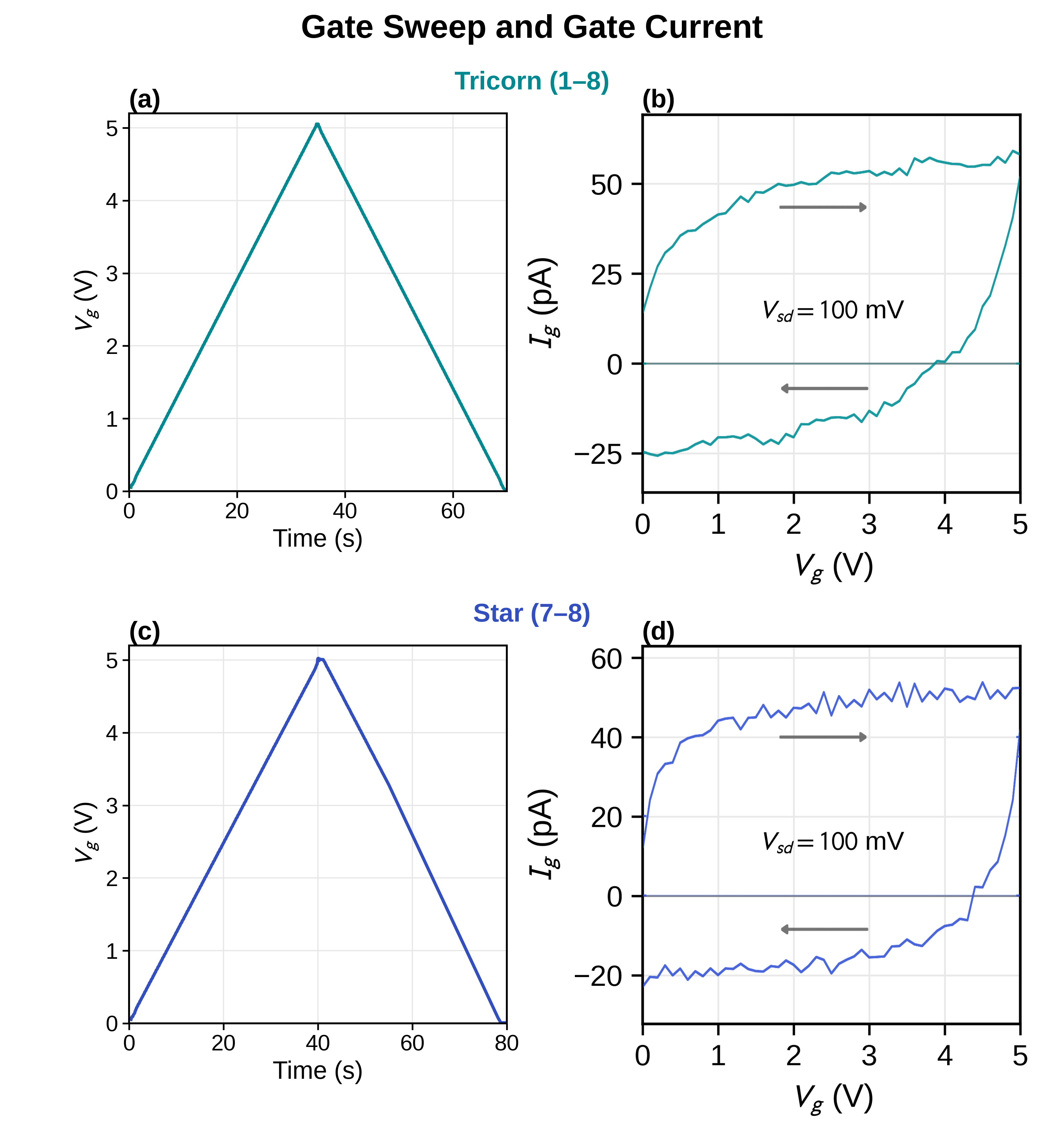}
    \caption{Gate-voltage sweep protocols (a,c) and simultaneously measured
    gate currents (b,d) for the tricorn (G41, contacts 1--8) and star
    (H43, contacts 7--8), respectively. Measurements were performed at
    $V_{\mathrm{sd}}=100$~mV. Arrows indicate the forward and backward gate
    sweeps. Traces were digitized from the original measurement plots.}
    \label{fig:si_selected_gate}
\end{figure}

The gate-voltage protocols and simultaneously measured gate currents are presented in Figure~\ref{fig:si_selected_gate}. The complete forward--backward sweeps take approximately 70 and 80~s for the tricorn and star, respectively. In both devices, the gate current changes markedly upon reversal of the sweep direction, consistent with capacitive charging and potentially charge trapping, in addition to any leakage contribution. The forward and backward transfer characteristics are also offset (Figure~\ref{fig:si_selected_IV}b,d). In particular, the magnitude of the measured gate current exceeds that of the source--drain current in the star. Since the displacement and leakage contributions, and the partitioning of the gate current between the source and drain electrodes, are not independently known, the measured gate current cannot be directly subtracted from the source--drain current. The electrical measurements are therefore used to compare the observed gate responses rather than to extract field-effect mobilities, carrier densities, threshold voltages or definitive majority-carrier polarities.

\subsection{Response to source--drain bias reversal}

\begin{figure}[!htbp]
    \centering
    \includegraphics[width=\textwidth,height=0.83\textheight,keepaspectratio]{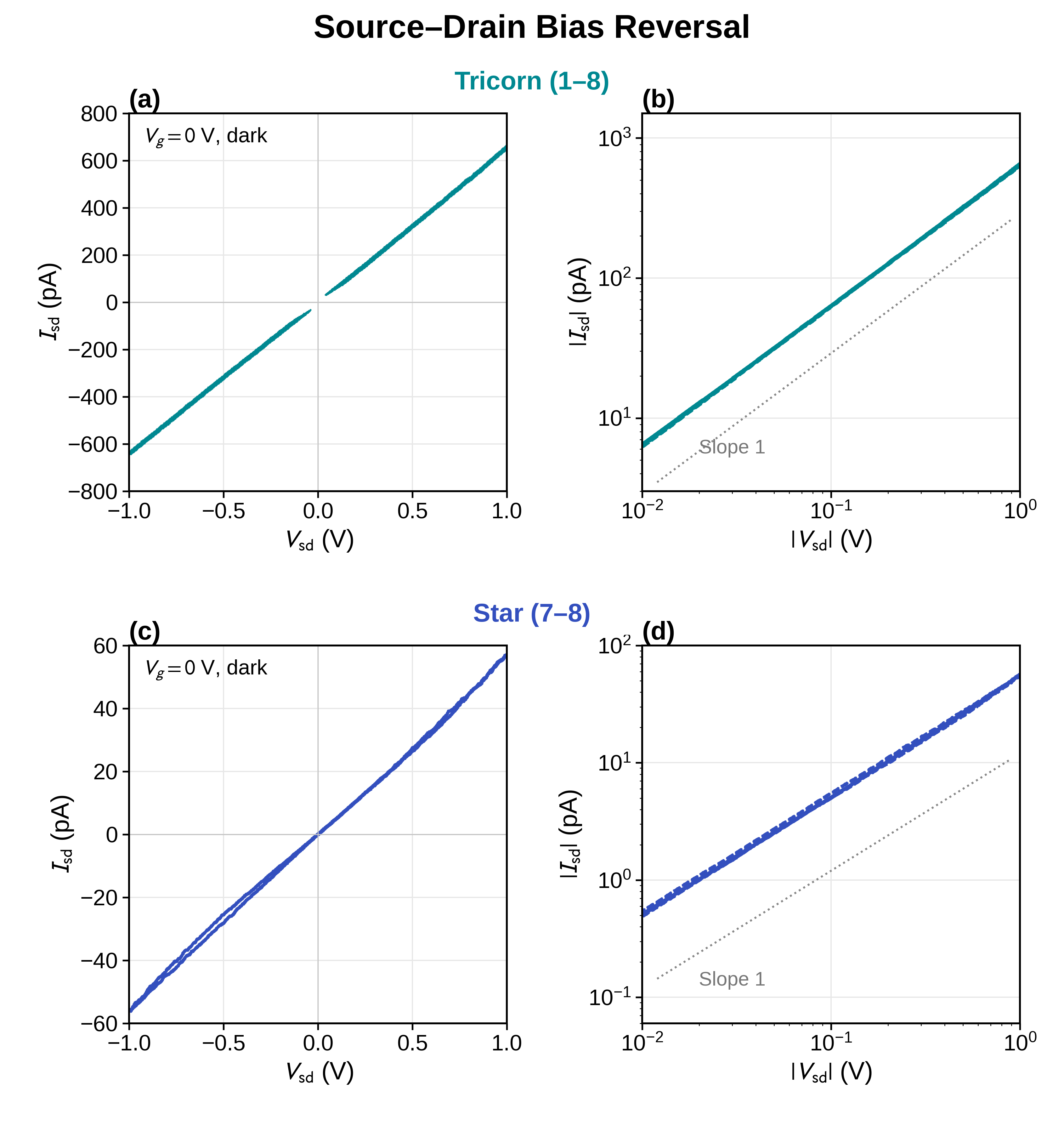}
    \caption{Dark bias-reversal measurements at $V_g=0$~V for the
    tricorn (G41, contacts 1--8; a,b) and star (H43, contacts 7--8; c,d).
    Left: signed current--voltage characteristics over the range
    $-1$ to $+1$~V. Right: absolute current as a function of absolute
    source--drain voltage on logarithmic axes, with the digitized
    positive- and negative-bias traces displayed together. The dotted
    gray line indicates a slope of unity. The selected traces were
    digitized from the original measurement plots. The short gap near
    zero bias in (a) arises from overlap with other traces in the original
    plot, which prevents unambiguous digitization of that interval.}
    \label{fig:si_selected_rectification}
\end{figure}

The selected contact pairs were further investigated by measuring the dark current--voltage characteristics over the range $-1\leq V_{\mathrm{sd}}\leq1$~V at $V_g=0$~V (Figure~\ref{fig:si_selected_rectification}). Both devices exhibit approximately symmetric current magnitudes upon reversal of the source--drain bias, together with an approximately linear voltage dependence. The absence of strong rectification suggests a predominantly resistive two-terminal response, although comparable injection barriers at the two electrodes cannot be excluded. The substantially lower current of the star persists over this extended bias range. A specific microscopic transport mechanism cannot be established without temperature-dependent measurements and independently determined contact resistances.

\clearpage

\clearpage

\clearpage

\clearpage

\printbibliography